\documentclass{jfm}
\usepackage{graphicx,natbib,amsmath,mathtools,latexsym,bm}
\usepackage{newtxtext,newtxmath,caption}
\usepackage{hyperref}
\newcommand{\RomanNumeralCaps}[1]
\linenumbers
\hypersetup{
    colorlinks = true,
    urlcolor   = blue,
    citecolor  = black,
}

\definecolor{red}{rgb}{1,0,0}
\newcommand{\red}[1]{{\color{red}#1}}
\definecolor{green}{rgb}{0,0.5,0}
\newcommand{\green}[1]{{\color{green}#1}}
\definecolor{blue}{rgb}{0,0,1}
\newcommand{\blue}[1]{{\color{blue}#1}}
\definecolor{orange}{rgb}{0.95,0.5,0}
\newcommand{\orange}[1]{{\color{orange}#1}}
\definecolor{purple}{rgb}{0.5,0,1}
\newcommand{\purple}[1]{{\color{purple}#1}}

\newcommand{\alphaC}{\alpha_{\scriptscriptstyle C}}
\newcommand{\alphaT}{\alpha_{\scriptscriptstyle T}}
\newcommand{\avg}[1]{\left\langle#1\right\rangle}

\newcommand{\basic}[1]{\overbar{#1}}
\newcommand{\curl}{\nabla\times}
\renewcommand{\d}[2]{\frac{\dd#1}{\dd#2}}
\newcommand{\dd}{{\rm d}}

\newcommand{\Eq}[1]{(\ref{#1})}

\newcommand{\EE}[1]{Equation\,(\ref{#1})}
\newcommand{\FF}[1]{Figure\,\ref{#1}}
\newcommand{\Fig}[1]{Fig.\,\ref{#1}}

\newcommand{\kappaC}{\kappa_{\scriptscriptstyle C}}
\newcommand{\kappaT}{\kappa_{\scriptscriptstyle T}}

\newcommand{\overbar}[1]{\mkern 1.5mu\overline{\mkern-1.5mu#1\mkern-1.5mu}\mkern 1.5mu}

\newcommand{\pp}[2]{\frac{\partial#1}{\partial#2}}
\newcommand{\ppn}[2]{\frac{\partial^2#1}{\partial#2^2}}
\newcommand{\RaC}{\textit{Ra}_{\scriptscriptstyle C}}
\newcommand{\RaT}{\textit{Ra}_{\scriptscriptstyle T}}
\newcommand{\Rao}{\textit{Ra}_0}
\newcommand{\Raob}{\textit{Ra}_{0,\beta}}
\newcommand{\Radag}{\textit{Ra}^\dagger}
\newcommand{\RaClobnd}{\textit{Ra}_{\scriptscriptstyle C}^{*,{\scriptscriptstyle\rm lo}}}
\newcommand{\RaChibnd}{\textit{Ra}_{\scriptscriptstyle C}^{*,{\scriptscriptstyle\rm hi}}}
\newcommand{\Ek}{\textit{Ek}}
\renewcommand{\Pr}{\textit{Pr}}
\newcommand{\Sc}{\textit{Sc}}
\newcommand{\Le}{\textit{Le}}

\newcommand{\unit}[1]{\V{\hat #1}}
\newcommand{\V}[1]{\bm{#1}}
\newcommand\sect[1]{\S\,\ref{#1}}
\newcommand{\ri}{r_{\rm i}}
\newcommand{\ro}{r_{\rm o}}
\newcommand{\Omegad}{\Omega_{\rm drift}}
\newcommand{\mspiral}{m_{\rm spiral}}
\newcommand{\Table}[1]{Table\,\ref{#1}}
\newcommand{\iRrho}{R_\rho^{-1}}
\newcommand{\kh}{k_{\rm h}}
\newcommand{\ii}{{\rm i}}
\newcommand{\sigmamax}{\sigma^{\rm max}}
\newcommand{\RaTc}{Ra_{\scriptscriptstyle T}^c}

\newcommand{\RaTtip}{Ra^{\dagger,\beta}}
\newcommand{\BlueAst}{\raisebox{-0.5ex}{\scalebox{2}{$\blue\ast$}}}
\newcommand{\GrnCross}{\raisebox{-0.2ex}{\scalebox{1.5}{$\green +$}}}
\newcommand{\RedDia}{\raisebox{-0.12ex}{\scalebox{1.32}{$\red\Diamond$}}}
\newcommand{\PurCir}{\scalebox{1.05}{$\purple\bigcirc$}}
\newcommand{\DiaAst}{\scalebox{1.4}{$\red\Diamond$}\kern-0.9em \raisebox{-0.04ex}{\scalebox{1.5}{$\blue\ast$\kern0.4mm}}}
\newcommand{\CirAst}{\scalebox{1.05}{$\purple\bigcirc$}\kern-0.98em \raisebox{-0.5ex}{\scalebox{1.98}{$\blue\ast$\kern0.15mm}}}
\newcommand{\DiaCross}{\scalebox{1.32}{$\red\Diamond$}\kern-0.88em \raisebox{0.05ex}{\scalebox{1.3}{$\green +$}}}
\newcommand{\CirCross}{\scalebox{1.1}{$\purple\bigcirc$}\kern-0.9473em \raisebox{-0.25ex}{\scalebox{1.6}{$\green +$}}}
\newcommand{\thinDia}{\scalebox{1.35}{$\red\lozenge$}}
\newcommand{\OrgTri}{\raisebox{-0.28ex}{\scalebox{1.5}{$\orange\triangle$}}}
\newcommand{\CirsAst}{\scalebox{1.05}{$\purple\bigcirc$}\kern-0.75em \raisebox{-0.02ex}{\scalebox{1.1}{$\blue\ast$}}}

\title[Semi-convection in a rotating spherical shell]{Semi-convection in a rotating spherical shell at low Rayleigh numbers}

\author[Y.-K. Tsang, C. Guervilly and G. R. Sarson]{Yue-Kin Tsang, C\'eline Guervilly and Graeme R. Sarson}

\affiliation{School of Mathematics, Statistics and Physics, Newcastle University, Newcastle upon Tyne, NE1 7RU, UK}

\begin{document}
\maketitle

\begin{abstract}
We consider semi-convection in a rotating spherical shell, including both cases of unstable and stable stratification as we gradually increase a stable compositional background gradient in the presence of an unstable thermal background gradient. We focus on low thermal and compositional Rayleigh numbers near the onset of convection. Using three-dimensional numerical simulations, we establish the nonlinear stability of the system with respect to the Rayleigh numbers. In particular, the system can become unstable to double-diffusive instabilities even when the thermal Rayleigh number is below its critical value for pure thermal convection. Importantly, this instability only occurs at strong rotation. We comprehensively survey the wide range of flow patterns arising in the long-time statistically steady state at different Rayleigh numbers. This includes retrograde large-scale flows as well as both prograde and retrograde small-scale spiral columns. Most interestingly, for a range of Rayleigh numbers, some of these different flow types can coexist in the system with minimal interaction. The Busse annulus is often used as an approximation to the spherical shell geometry. Here, we solve analytically the linear stability problem of a semi-convective system in a Busse annulus and find that our results for the spherical system can be understood in terms of the two linear modes of the Busse annulus.
\end{abstract}

\begin{keywords}
double diffusive convection, rotating flows, buoyancy-driven instability
\end{keywords}

\section{Introduction}
\label{sec:intro}

In double-diffusive convection, density perturbation and hence the buoyancy force results from the fluctuations of two scalar fields with very different diffusivities. The difference in diffusivities ensures a vast difference in the rate of homogenisation of the two scalars which, as noted by \cite{Stommel56}, is the key to the generation of convection here. Without loss of generality, we assume the fast-diffusing component is temperature $T$, which is the case in many geophysical and astrophysical applications. We refer to the slow-diffusing component as the composition $C$, which often represents the concentration of a solute in the fluid. Assuming the effect of the solute is to increase the fluid density $\rho$ (e.g. salt in the ocean), we adopt the following linear equation of state,
\begin{equation}
\rho(T,C) = \rho_0 [ 1 - \alphaT (T - T_0) + \alphaC (C - C_0) ].
\label{eos}
\end{equation}
In \Eq{eos}, $T_0$ and $C_0$ are respectively some chosen reference values for the temperature and composition, $\rho_0=\rho(T_0,C_0)$ is the reference density, and the expansion coefficients $\alphaT$ and $\alphaC$ are both positive.

In the case of pure thermal convection, a necessary condition for instabilities is that in the equilibrium state of rest, the fluid is unstably stratified or `top-heavy', i.e. the equilibrium density $\basic\rho$ decreases in the direction of gravity $\V g$, or in terms of the buoyancy frequency $N_0$,
\begin{equation}
N_0^2 = \frac{\V g}{\rho_0} \cdot \nabla \basic\rho < 0.
\end{equation}
Now with \Eq{eos}, the equilibrium density stratification, and hence the buoyancy frequency, depends on the gradients of both the equilibrium temperature $\basic T$ and the equilibrium composition $\basic C$,
\begin{equation}
N_0^2 = (-\alphaT \nabla \basic T + \alphaC \nabla \basic C) \cdot \V g.
\end{equation}
Different scenarios with different physical applications then arise depending on the direction and magnitude of the two background gradients $\nabla \basic T$ and $\nabla \basic C$.

The most investigated form of double-diffusive convection is arguably the fingering regime where $\V g \cdot \nabla \basic T < 0$ and $\V g \cdot \nabla \basic C < 0$. In this case, both $\basic T$ and $\basic C$ decrease in the direction of gravity. Thus, the temperature is inducing a stable stratification and the composition an unstable one. Considering a bounded planar geometry, \cite{Stern60} predicted instability can occur in this configuration even when the combined effect of temperature and composition results in a total stratification that is statically stable, i.e. $N_0^2>0$. A result of this instability is the formation of `salt fingers'---an array of alternating thin columns of sinking salty water and rising fresh water. Subsequently, experiments in rectangular electrodeposition cells \citep{Hage10,Kellner14} and linear stability analysis \citep{Schmitt11} showed that salt fingers, rather than Rayleigh--B\'enard convection rolls, can also form when the total stratification is statically unstable with $N_0^2<0$. `Fingering convection' is particularly relevant for the subtropical ocean \citep{Schmitt03} where heating and evaporation at the sea surface lead to warm and salty water overlying cooler and fresher water. Beyond the Earth, fingering convection is also an important mixing process inside low-mass red giant stars \citep{Charbonnel07, Traxler11, Lagarde18} where a peculiar nuclear reaction \citep{Ulrich72} sets up a layer of destabilising composition stratification above the hydrogen-burning shell.

A second scenario of double-diffusive convection is when $\V g \cdot \nabla \basic T > 0$ and $\V g \cdot \nabla \basic C < 0$. Here, temperature and composition are both destabilising and the overall density stratification at equilibrium is always top-heavy, i.e. $N_0^2<0$. The main application of this regime is to the Earth's outer core, in which convection of molten iron generates the geomagnetic field. The secular cooling of the planet and the release of light elements due to the solidification of iron near the inner core boundary respectively set up the destabilising temperature and composition background gradients that drive the flow. It is of great interest to relate the morphology of the geomagnetic field to the relative strength of the two driving forces. Initial efforts had focused on the double-diffusive problem without a magnetic field \citep{Breuer10, Trumper12}. These were then followed by investigations of the full dynamo problem \citep{Takahashi14, Tassin21, Fan25, Naskar26}. All these works employed a rotating spherical shell geometry. We mention in passing the interesting study of \cite{Manglik10} on Mercury's dynamo. To model a stably stratified layer under the core--mantle boundary, they constructed an equilibrium density stratification that is in the fingering regime within a top layer and statically unstable in the rest of the spherical shell.

In this paper, we are interested in a third and, comparatively speaking, less explored regime of double-diffusive convection in which $\V g \cdot \nabla \basic T > 0$ and $\V g \cdot \nabla \basic C > 0$. Thus the fast-diffusing temperature is destabilising and the slow-diffusing composition is stabilising. This regime is sometimes called oscillatory double-diffusive convection or diffusive convection. Here, we adopt the name semi-convection, and we use it for both cases of $N_0^2<0$ and $N_0^2 \geqslant 0$. Oscillatory instability in this regime was first mentioned in \cite{Stern60} and studied in detail in subsequent analysis \citep{Gershuni63,Walin64} within the context of oceanography \citep{Veronis65}, engineering \citep{Sani65} and astrophysics \citep{Kato66}. The first experimental study of semi-convection was carried out by \cite{Turner64} which demonstrated the phenomenon of layering---horizontal well-mixed turbulent layers separated by sharp interfaces of steep temperature and composition gradients.

Semi-convection is pertinent for a diverse range of natural systems. In oceanography, water columns in the polar regions are susceptible to semi-convection \citep{Kelley03}: Atlantic waters entering the Arctic Ocean \citep{Timmermans08} and melting of ice shelves in Antarctica \citep{Rosevear21} both result in cold and fresh water overlying warm and salty water. In energy research, the solar pond is being developed as a technology of renewable energy. The bottom of a reservoir of water is heated up by the penetrating sunlight. The challenge is then to suppress convection using a stabilising salinity gradient so that hot water is trapped and stored at the bottom \citep{Weinberger64}. In stellar physics, the shrinking of the hydrogen-burning convective core in some main sequence stars creates a semi-convective zone between the core and the radiative envelope \citep{Merryfield95}.

\begin{figure}
\centering
\includegraphics[width=0.497\textwidth]{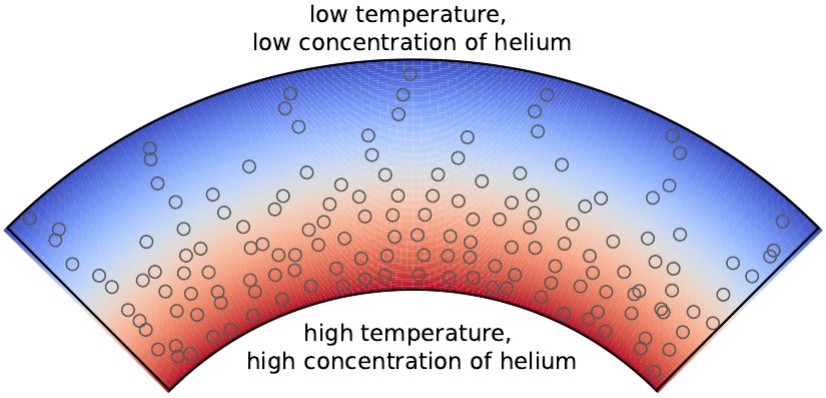}
\caption{Schematic representation of a helium-rain layer in the interior of Saturn. Circles represent helium, the heavier component in the hydrogen--helium mixture. Red represents high temperature and blue is low temperature.}
\label{layer}
\end{figure}

For the present study, we are loosely motivated by the application of semi-convection in gaseous giant planets. The traditional interior models of Saturn and Jupiter assume a layered structure comprising a compact rocky and icy core in the centre, a mixture of liquid metallic hydrogen and liquid helium enveloping the core, and an outermost layer of molecular hydrogen and helium \citep{Guillot99}. Secular cooling means temperature is decreasing radially outwards, driving a dynamo in the metallic envelope. In Saturn, the temperature and pressure about the boundary of the molecular--metallic transition are such that hydrogen and helium become immiscible and phase-separate \citep{Morales13}, with the heavier helium `raining' inwards. Consequently, between the molecular and the metallic envelopes, a `helium-rain layer' is formed in which helium is settling at the bottom to create a stablising composition stratification within the layer \citep{Stevenson77}. This is illustrated by the schematic shown in \Fig{layer}.
\cite{Stevenson82} showed that the helium-rain layer could filter out the non-axisymmetric components of the magnetic field generated in the dynamo region. This would explain the extremely small magnetic dipole tilt \citep{Dougherty18} observed above the planetary surface. A key assumption in this argument is that inside the helium-rain layer, differential rotation exists but large-scale convective motion is inhibited. We can see from \Fig{layer} that the configuration of the helium-rain layer is susceptible to semi-convection. So even with a stabilising composition gradient, large-scale fluid flow may still be possible via semi-convection. Another  modification to the traditional interior models gives rise to a second scenario of semi-convection in gaseous giants. Gravity measurements for Jupiter from the Juno mission \citep{Wahl17} and ring seismology for Saturn using the Cassini data \citep{Hedman13, Mankovich21} provide strong evidences that both planets possess a dilute core instead of a compact one. For a dilute core, heavy elements mix into the hydrogen--helium envelope such that their abundance decreases with radius, hence setting up a composition gradient that facilitates semi-convection. For both a stably-stratified layer and a dilute core, it is of great interest to understand their stability \citep{Markham24, Tulekeyev24} and investigate the types of flow pattern that may emerge at the onset of instabilities.

With applications to planetary interiors in mind, it is crucial to account for the combined effects of rotation and a spherical domain. While local properties may be investigated using a Cartesian domain \citep{Masuda78, Moll17, Liang21}, our main concern here are global characteristics; we therefore consider semi-convection in a rotating spherical shell. As mentioned above, double-diffusive convection in a rotating spherical shell has been studied by the geodynamo community when both the temperature and composition are destabilising. For fingering convection and semi-convection in the spherical geometry, the avenue was opened by \cite{Net12}. They investigated the linear stability of both fingering convection and semi-convection at selected Ekman ($\Ek$), Prandtl ($\Pr$) and Lewis ($\Le$) numbers (defined below), and traced the neutral curves on the $\RaC$--$\RaT$ phase plane, where $\RaT$ and $\RaC$ are the Rayleigh number quantifying the buoyancy force due to the temperature and composition respectively. Further linear stability analyses were carried out by \cite{Silva19}, \cite{Monville19} and \cite{Mather21}, each covering a different range of the control parameters and/or employing different boundary conditions (\cite{Monville19} used a full sphere in their study). For fully nonlinear simulations of double-diffusive convection, the fingering regime was studied by \cite{Monville19}, \cite{Mather21}, \cite{Guervilly22} and \cite{Gray26} in the presence of rotation while \cite{Tassin24} considered the non-rotating case. For rotating semi-convection, \cite{Monville19} contains a preliminary study of the linear onset and nonlinear calculation in the Appendix. \cite{Mather21} performed nonlinear simulations of semi-convection for a limited range of $\RaC$---covering about half an order of magnitude---and discussed in details the flow morphology of one chosen case. They also considered the dynamo action of the system. \cite{Fuentes25} documented numerical experiments of rotating semi-convection in a full sphere for a single pair of $(\RaC,\RaT)$ at different $\Ek$. Recently, \cite{Pruzina26} investigated numerically the formation and evolution of staircases in semi-convection. They also showed that semi-convective flows can drive dynamos (mostly in the weak field regime) at low magnetic Prandtl number less than 1.

In this paper, we continue the exploration of semi-convection in a rotating spherical shell, focusing on low Rayleigh numbers. More precisely, we consider $\RaT$ close to the critical Rayleigh number of pure thermal convection. Our first goal is to examine the long-time statistically steady solutions in a suite of fully nonlinear simulations of semi-convection that start from finite-amplitude initial conditions. We systematically survey the $\RaC$--$\RaT$ phase plane to: (i) map out a stability diagram and (ii) obtain a comprehensive picture of the various flow morphologies emerging in different parts of the phase plane. We do this for different values of $\Ek$. The second objective of this paper is to provide some qualitative understanding to these observed flow patterns and the transition between them as the Rayleigh numbers $(\RaC,\RaT)$ vary. To this end, we follow the approach of \cite{Busse02b} and consider semi-convection in a rotating cylindrical annulus with inclined top and bottom boundaries. Such an annulus model has been used as a proxy to study thermal convection columns (thermal Rossby waves) outside the tangent cylinder of a spherical shell \citep{Busse86a}. Under the assumption of rapid rotation, the annulus model effectively reduces to a $\beta$-plane model, making it analytically tractable \citep{Busse86b,Busse02a}. Linear stability of double-diffusive convection on a $\beta$-plane was first investigated by \cite{Busse02b} in the limit of $\Le$\,$\gg$\,1 and later by \cite{Simitev11} for general parameter values. \cite{Simitev11} was the first to demonstrate the complexity of the stability boundary that can arise. This was mainly done using a single eigenmode at a particular wavenumber. The range of negative $\RaC$ considered in \cite{Simitev11} was somewhat limited and so the full stability picture in the semi-convection regime was not completely captured. In this study, we compute the overall linear stability boundary on the $\RaC$--$\RaT$ phase plane for semi-convection in the $\beta$-plane model, covering a wide range of $\RaC$ to capture all the important features. Furthermore, we disentangle the complex topology of the instability region based on the physical origin of the unstable modes. Remarkably, we find that these two-dimensional linear results provide very useful guidelines for interpreting our fully nonlinear three-dimensional simulations in a spherical shell. The findings in \cite{Simitev11} hinted at issues with the asymptotic analysis of \cite{Busse02b} (see also \cite{Monville19}). Here, we present asymptotic results in the $\Le$\,$\gg$\,1 limit that correctly predict how the neutral curve scales with the Ekman number in the $\beta$-plane model. This two-dimensional result again prove to be valuable as it helps us understand qualitatively the behaviour of the stability boundary at different rotation rates in our spherical shell simulations.

\section{Mathematical model}
\label{sec:model}

\subsection{Governing equations}

We consider an incompressible fluid in a rotating spherical shell of inner radius $\ri$ and outer radius $\ro$. The flow $\V u(r,\theta,\phi,t)$ is driven by the buoyancy force due to the fluctuations in temperature $T$ and composition $C$. Here, $(r,\theta,\phi)$ are the standard spherical coordinates based on the rotation axis and $t$ is time. As described in \sect{sec:intro}, $C$ represents the concentration of heavy elements in the fluid, such as helium in a hydrogen--helium mixture. Using the Oberbeck--Boussinesq approximation \citep{Oberbeck79, Boussinesq03, Spiegel60}, the equations governing the time evolution of $\V u$, $T$ and $C$ are:
\begin{subequations}
\begin{align}
\pp{\V u}t + (\V u \cdot \nabla) \V u + 2 \Omega \unit z \times \V u &= -\frac1{\rho_0} \nabla \Pi + \frac\rho{\rho_0} \V g + \nu \nabla^2 \V u, \\
\nabla \cdot \V u &= 0, \\
\pp{T}t + \V u \cdot \nabla T &= \kappaT \nabla^2 T,
\label{T_eq}\\
\pp{C}t + \V u \cdot \nabla C &= \kappaC \nabla^2 C.
\label{C_eq}
\end{align}
\label{model}%
\end{subequations}
Above, $\Pi$ is pressure, $\rho$ is the density of the fluid and its volume average is taken as the reference density $\rho_0$. $\Omega$ is the angular velocity of the rotating shell and $\unit z$ is the unit vector along the axis of rotation. $\V g$ is the acceleration due to gravity, $\nu$ is the kinematic viscosity, $\kappaT$ and $\kappaC$ are respectively the diffusivities of temperature and composition, and importantly $\kappaT \gg \kappaC$. We take $\V g = -(g_{\rm o}/\ro) r \unit r$ where $g_{\rm o}$ is the magnitude of $\V g$ at $r=\ro$ and $\unit r$ is the unit vector in the radial direction. The equation of state is given in \Eq{eos}.

\subsection{Boundary conditions and the equilibrium states}

At both the inner and outer boundaries, $\V u$ satisfies the impenetrable and stress-free conditions:
\begin{equation}
u_r = 0, \quad \pp{}r \left( \frac{u_\theta}r \right) = 0, \quad \pp{}r \left( \frac{u_\phi}r \right) = 0 \quad \text{at} \quad r=\ri, \ro\,,
\end{equation}
while $T$ and $C$ have constant prescribed negative radial gradients:
\begin{subequations}
\begin{gather}
\pp{T}r  = -h_{\rm i}\,, \quad \pp{C}r = -f_{\rm i} \quad \text{at} \quad r=\ri\,, \\
\pp{T}r  = -h_{\rm o}\,, \quad \pp{C}r = -f_{\rm o} \quad \text{at} \quad r=\ro\,,
\end{gather}
\label{tc_bc}%
\end{subequations}
where $h_{\rm i}, f_{\rm i}, h_{\rm o}, f_{\rm o}$\,$>$\,$0$. This configuration is suitable for semi-convection, where the fluid has a higher temperature and a higher concentration of heavy elements near the inner boundary.

Assuming the equilibrium temperature $\basic T$ and equilibrium composition $\basic C$ are steady, solving \Eq{T_eq} and \Eq{C_eq} with $\V u = \V 0$ and the boundary conditions \Eq{tc_bc} gives the expressions:
\begin{subequations}
\begin{align}
\basic T(r) &= h_{\rm i} \ri^2 \bigg( \frac1r - \frac 1{\ri} \bigg), \\
\basic C(r) &= f_{\rm i} \ri^2 \bigg( \frac1r - \frac 1{\ri} \bigg),
\end{align}
\label{Ts_Cs}%
\end{subequations}
which imply the constraints for the prescribed gradients $\ri^2 h_{\rm i} = \ro^2 h_{\rm o}$ and $\ri^2 f_{\rm i} = \ro^2 f_{\rm o}$. We take $h_{\rm i}$ and $f_{\rm i}$ as the control parameters. $h_{\rm o}$ and $f_{\rm o}$ are fixed once $h_{\rm i}$ and $f_{\rm i}$ are specified. Using a fixed gradient condition at both boundaries without any further constraints means $\basic T$ and $\basic C$ are only determined up to an arbitrary constant. In deriving \Eq{Ts_Cs}, these constants are fixed by setting $\basic T(\ri)=0$ and $\basic C(\ri)=0$.

In the followings, the temperature perturbation $\Theta$ and composition perturbation $\xi$ are defined by:
\begin{subequations}
\begin{align}
T(r,\theta,\phi,t) &= \basic T(r) + \Theta(r,\theta,\phi,t), \\
C(r,\theta,\phi,t) &= \basic C(r) + \xi(r,\theta,\phi,t).
\end{align}
\label{tscs_def}%
\end{subequations}
The perturbations $\Theta$ and $\xi$ obey the equations:
\begin{subequations}
\begin{align}
\pp{\Theta}t + \V u \cdot \nabla \Theta &= -u_r \d{\basic T}r + \kappaT \nabla^2 \Theta, \\
\pp{\xi}t + \V u \cdot \nabla \xi &=  -u_r \d{\basic C}r + \kappaC \nabla^2 \xi,
\end{align}
\end{subequations}
and satisfy the boundary conditions:
\begin{subequations}
\begin{equation}
\pp{\Theta}r = \pp{\xi}r = 0,  \quad \text{at} \quad r=\ri,\ro\,.
\end{equation}
\label{Theta_xi_BC}%
\end{subequations}
We set the volume average of $\Theta$ and $\xi$ (which are independent of time) to zero in order to fix the arbitrary constants arising from the use of fixed gradient boundary conditions \Eq{Theta_xi_BC}.

\subsection{Non-dimensionalization and simulation parameters}
\label{sec:non-dim}

We use the thickness of the spherical shell $D = \ro - \ri$ as the unit of length and the viscous diffusion time $D^2/\nu$ as the unit of time. The units for the velocity, pressure, temperature and composition are, respectively, $\nu/D$, $\rho_0(\nu/D)^2$, $\ro\nu^2/(g_{\rm o}\alphaT D^4)$ and $\ro\nu^2/(g_{\rm o}\alphaC D^4)$. Then the non-dimensional $\basic T$ and $\basic C$ are:
\begin{subequations}
\begin{align}
\basic T(r) &= \frac{\RaT}{Pr} \frac\Gamma{1-\Gamma} \bigg( \frac\Gamma{1-\Gamma} \frac1r - 1 \bigg), \\
\basic C(r) &= \frac{|\RaC|}{Sc} \frac\Gamma{1-\Gamma} \bigg( \frac\Gamma{1-\Gamma} \frac1r - 1 \bigg),
\end{align}
\label{ndTsCs}%
\end{subequations}
and the non-dimensional governing equations are:
\begin{subequations}
\begin{align}
\pp{\V u}t + (\V u \cdot \nabla) \V u + \frac2{\Ek} \unit z \times \V u &= -\nabla \Pi' + (\Theta - \xi) r \unit r + \nabla^2 \V u,  \label{u_eq} \\
\nabla \cdot \V u &= 0, \\
\pp{\Theta}t + \V u \cdot \nabla \Theta &= \frac{\RaT}{\Pr} \bigg(\frac\Gamma{1-\Gamma}\bigg)^{\!2}\, \frac{u_r}{r^2} + \frac1{\Pr} \nabla^2 \Theta, \\
\pp{\xi}t + \V u \cdot \nabla \xi &= \frac{|\RaC|}{\Sc} \bigg(\frac\Gamma{1-\Gamma}\bigg)^{\!2}\, \frac{u_r}{r^2} + \frac1{\Sc} \nabla^2 \xi.
\end{align}
\label{ndmodel}%
\end{subequations}
Above, $\Pi'=\Pi-\basic \Pi$ is a reduced pressure with $\basic \Pi$ the pressure at equilibrium. The dimensionless numbers in \Eq{ndTsCs} and \Eq{ndmodel} are defined as:
\begin{gather}
\Gamma = \frac{\ri}{\ro}, \hspace{0.38cm}
\Pr = \frac{\nu}{\kappaT}, \hspace{0.38cm}
\Sc = \frac{\nu}{\kappaC}, \hspace{0.38cm}
\Ek = \frac\nu{\Omega D^2}, \hspace{0.38cm}
\RaT = \frac{g_{\rm o } \alphaT D^5 h_{\rm i}}{\ro \nu \kappaT}, \hspace{0.38cm}
\RaC = -\frac{g_{\rm o} \alphaC D^5 f_{\rm i}}{\ro \nu \kappaC}.
\label{nondimnum}
\end{gather}
Thus by definition, the thermal Rayleigh number $\RaT>0$ and the compositional Rayleigh number $\RaC < 0$. We also define the Lewis number $\Le$ and its inverse $\tau=\Le^{-1}$ in terms of the Prandtl number $\Pr$ and the Schmidt number $\Sc$ as follows:
\begin{equation}
\Le = \tau^{-1} = \frac{\Sc}{\Pr} = \frac{\kappaT}{\kappaC}.
\end{equation}
We solve \Eq{ndmodel} numerically using the open source package XSHELLS \citep{Schaeffer17} which makes use of the fast spherical harmonic transform developed by \cite{Schaeffer13}. All simulations start with finite-amplitude perturbations of $O(1)$ in our units in one or all of $(\V u,\Theta,\xi)$. The resolution of the simulations varies. In the radial direction (where finite difference is employed), it ranges from 144 to 192 grid points. For the angular directions, the maximum spherical harmonics degree $\ell_{\rm max}$ and order $m_{\rm max}$ ranges from 127 to 191 and we use $\ell_{\rm max} = m_{\rm max}$. For all the results presented here, the radius ratio is fixed at $\Gamma=0.6$  ($\ri=1.5$ and $\ro=2.5$), inspired by studies on the stably stratified layer in Saturn's interior \citep{Yan21}. In accord with the situation in planetary interiors where $Pr$ is small \citep{Garaud18}, we also fix $\Pr=0.3$ and $\Sc=3$. Hence $\Le=10$ or $\tau=0.1$. We then examine the behaviour of the system over the $\RaC$--$\RaT$ phase plane for three different values of $\Ek$.

\section{Results at strong rotation: $\Ek$ = $\mathbf{10^{-5}}$}
\label{sec:Ek5}

We start with the case of strong rotation at $\Ek=10^{-5}$. A measure of the strength of stratification relative to that of the rotation is the ratio $|N_0^2|/\Omega^2$. In non-dimensional form, it is given by
\begin{equation}
\frac {|N_0^2(r)|}{\Omega^2} = \big| \iRrho-1 \big| \frac{\Ek^2 \RaT}{\Pr} \left( \frac\Gamma{1-\Gamma}\right)^2 \frac1r.
\label{NOmega}
\end{equation}
In \Eq{NOmega}, $\iRrho$ is the inverse density ratio defined as $\iRrho=|\alphaC \nabla \basic C|/|\alphaT \nabla \basic T|$ where $\basic T$ and $\basic C$ are the dimensional equilibrium profiles. In terms of the dimensionless numbers,
\begin{equation}
\iRrho = \frac{|\RaC|}{\RaT Le}.
\end{equation}
\FF{NOmega_Energy5}(a) shows the values of $\iRrho$ and $|N_0^2(\ri)|/\Omega^2$ (the maximum of $|N_0^2|/\Omega^2$) for our simulations at $\Ek=10^{-5}$, covering both $\iRrho < 1$ ($N_0^2 < 0$) and $\iRrho \geqslant 1$ ($N_0^2 \geqslant 0$).
\begin{figure}
\centering
\includegraphics[width=\textwidth]{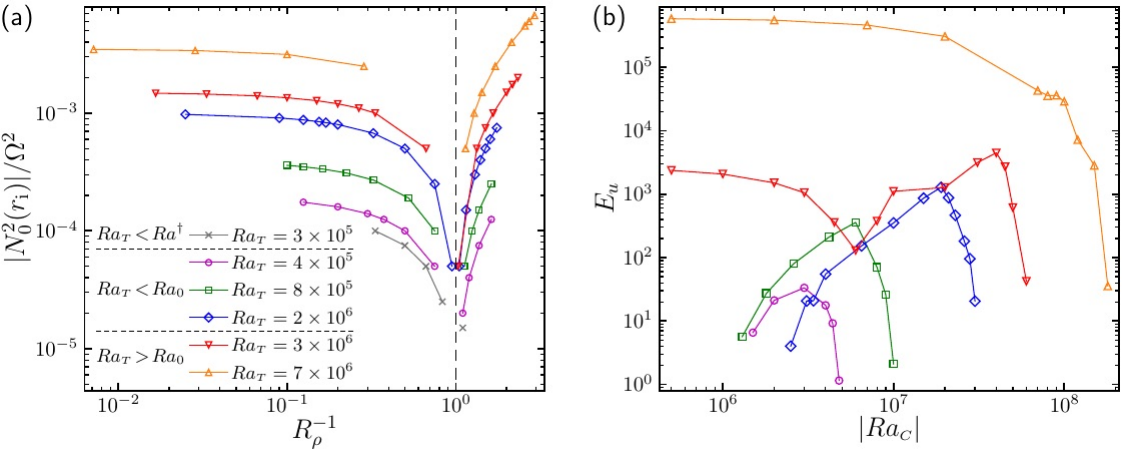}
\caption{(a) Normalised squared buoyancy frequency $N_0^2$, given in \Eq{NOmega}, at the inner radius $\ri$ versus the inverse density ratio $\iRrho$ for the suite of simulations at $\Ek=10^{-5}$ (four cases with $N_0^2=0$ are not plotted). The dashed line indicates $\iRrho=1$ ($N_0^2=0$). $\Rao$ is the critical Rayleigh number for pure thermal convection and $\Radag$ is the value of $\RaT$ at the lowest tip of the semi-convective tongue discussed in \sect{sec:stab}. (b) Time-averaged kinetic energy $E_u$ defined below \Eq{KE} as a function of the compositional Rayleigh number $|\RaC|$ for the same suite of simulations.}
\label{NOmega_Energy5}
\end{figure}
We see that $|N_0^2|/\Omega^2 \ll 1$ in these simulations, indicating the dominant effect of rotation. A useful diagnostic is the kinetic energy calculated as
\begin{eqnarray}
E_u(t) = \frac12 \int_0^{2\pi} \!\!\!\! \int_0^\pi \!\!\!\! \int_{\ri}^{\ro} |\V u(r,\theta,\phi,t)|^2\, r^2\! \sin\theta\, \dd r \dd\theta \dd \phi,
\label{KE}
\end{eqnarray}
and its time average $E_u \equiv \avg{E_u(t)}_t$ where $\avg{\cdot}_t$ denotes time averaging over a statistically steady state. \FF{NOmega_Energy5}(b) shows the variation of $E_u$ with $|\RaC|$ which we shall discuss further below.

\begin{figure}
\centering
\includegraphics[width=\textwidth]{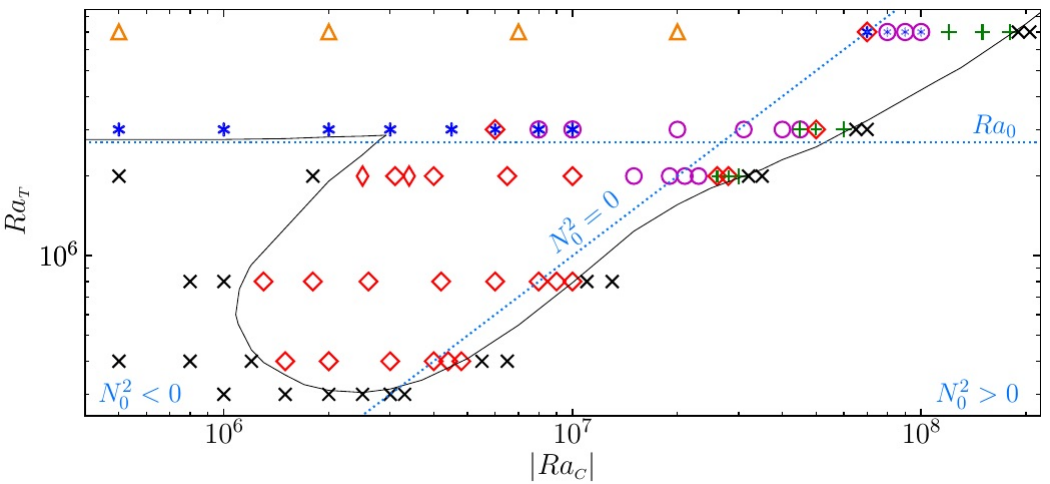}
\caption{$\RaC$--$\RaT$ phase diagram for semi-convection in a spherical shell at $\Ek = 10^{-5}$ indicating the flow morphology found at different Rayleigh numbers. The meanings of the symbols are detailed in \sect{sec:morphology}. The solid black curve is the linear stability boundary discussed in \sect{sec:stab}. $N_0^2$ is the squared buoyancy frequency and $\Rao$ is the critical Rayleigh number of pure thermal convection ($\RaC=0$).}
\label{phase5}
\end{figure}

The following sections concern the stability and flow morphology at different Rayleigh numbers. We consider six different $\RaT$ (listed in \Fig{NOmega_Energy5}(a)) and cover a broad range of $\RaC$ for each $\RaT$. The key results are summarised by the $\RaC$--$\RaT$ phase diagram in \Fig{phase5}.

\subsection{Global and linear stability}
\label{sec:stab}

We first study the stability of the system. The black crosses in \Fig{phase5} represent decaying solutions of \Eq{ndmodel}, i.e. $E_u \to 0$ as $t \to \infty$. Since finite-amplitude initial conditions are employed, it means the system is globally (or nonlinearly) stable \citep{Joseph76} at these values of $(\RaC,\RaT)$. All other symbols in \Fig{phase5} indicate the solutions grow and reach a statistically steady state. We examine separately the situations of $\RaT > \Rao$ and $\RaT < \Rao$, where $\Rao \approx 2.69 \times 10^6$ is the critical Rayleigh number for pure thermal convection (i.e. $C=0$) in our setup at $\Ek=10^{-5}$ and determined numerically using XSHELLS.

For $\RaT > \Rao$, we see that at small $|\RaC|$, the system becomes unstable when $\RaT$ barely exceeds $\Rao$, suggesting the effect of the composition is almost negligible. At large $|\RaC|$, the system is statically stable with $N_0^2 > 0$. Nonetheless, double-diffusive instability can develop if $\RaT$ is larger than some threshold. This threshold increases with $|\RaC|$, reflecting the stabilising effect of the composition.

The most curious feature of \Fig{phase5} is the unstable `tongue' extending into the region of $\RaT < \Rao$ where pure thermal convection is impossible, despite the fact that the composition gradient is stabilising. Such destabilisation by the addition of a stabilising density gradient has been discussed in many previous linear and nonlinear studies of double-diffusive systems \citep[e.g.][]{Masuda78, Acheson80, Pearlstein81, Simitev11, Monville19}. Within this tongue of semi-convective instability, the system is unstable over a finite range of $\RaC$ for a given $\RaT$, regardless of the sign of $N_0^2$. The lowest tip of the tongue has $\RaT = \Radag \approx 3.05 \times 10^5$ below which the system is stable for all values of $\RaC$.

Another way of viewing this stability result is that there are two critical values $\RaClobnd$ and $\RaChibnd$ which are functions of $\RaT$. The system is unstable if:
\begin{subequations}
\begin{alignat}{3}
|\RaClobnd| < |\RaC| < |\RaChibnd| & \quad\text{for}\quad & \Radag &< \RaT < \Rao,\\
|\RaC| < |\RaChibnd| & \quad\text{for}\quad &\Rao &< \RaT.
\label{stab_bnd2}
\end{alignat}
\label{stab_bnd}%
\end{subequations}
A minor exception for \Eq{stab_bnd2} is when $\RaT$ is extremely close to $\Rao$, we shall discuss this further when we consider larger $\Ek$ in \sect{sec:largeEk}. 

For non-rotating semi-convection in the planar geometry, finite amplitude instability may occur when the system is still linearly stable \citep{Veronis65, Sani65, Schladow87,Li24}. By solving the linearised version of \Eq{ndmodel}---where the terms $(\V u \cdot \nabla) \V u$, $(\V u \cdot \nabla)\Theta$ and $(\V u \cdot \nabla)\xi$ are dropped---with small initial perturbations, we determine the linear stability of our rotating system at many pairs of $(\RaC,\RaT)$. From these results, we construct a rough linear stability boundary on the $\RaC$--$\RaT$ phase plane (black solid curve in \Fig{phase5}) and compare it to the nonlinear results. This crude procedure does not yield any evidence of finite amplitude instability, but we note that we have not systematically searched for subcritical instability in our system.

\subsection{Flow morphology}
\label{sec:morphology}

In this section, we describe the variety of interesting flow morphology observed at late time in our simulations for different $\RaT$ and $\RaC$. A qualitative understanding of these observations will follow in \sect{sec:bplane}. The simulations are run until the system reaches and stays for a considerable amount of time in a statistically steady state. But we caution that previous studies \citep[e.g.][]{Guervilly22} demonstrated it is sometimes possible for a double-diffusive system to stay in a quasi-steady state for a very long time before evolving to another state.

For every case reported below, we show snapshots of (i) $\Theta$ on the spherical surface in the middle of the domain, (ii) $u_r$ on the equatorial plane and (iii) $u_\phi$ on a meridional section. For $\xi$, we find that it has a similar structure to $\Theta$, apart from a possible phase shift or difference in amplitude, or both. We also plot the time-averaged kinetic energy spectrum $F_u(m,r)$ as a function of the azimuthal wavenumber (i.e. the spherical harmonic order) $m$ at three different radius $r$. $F_u(m,r)$ is defined by:
\begin{equation}
\sum_{m=0}^\infty F_u(m,r) = \avg{ \frac12 \int_0^{2\pi} \!\!\!\! \int_0^\pi |\V u(r,\theta,\phi,t)|^2 \sin\theta\, \dd\theta\, \dd \phi}_{\!t}.
\label{F_u}
\end{equation}

We first present in \sect{sec:thermal} to \sect{sec:sc_broad} four elementary flow patterns located at different parts of the $\RaC$--$\RaT$ phase plane. We then show that these patterns may overlap and produce more complicated behaviour at other values of $(\RaC,\RaT)$.

\subsubsection{Thermal-like spirals}
\label{sec:thermal}

\begin{figure}
\centering
\includegraphics[width=\textwidth]{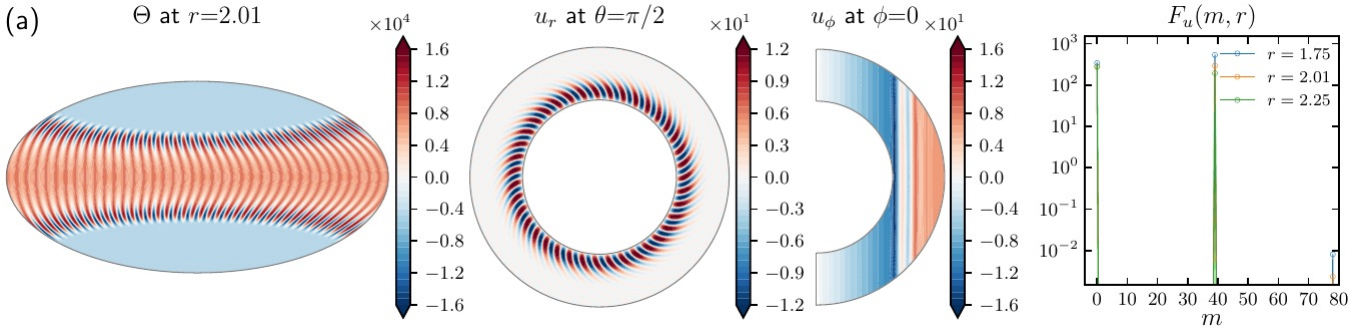}\\
\includegraphics[width=\textwidth]{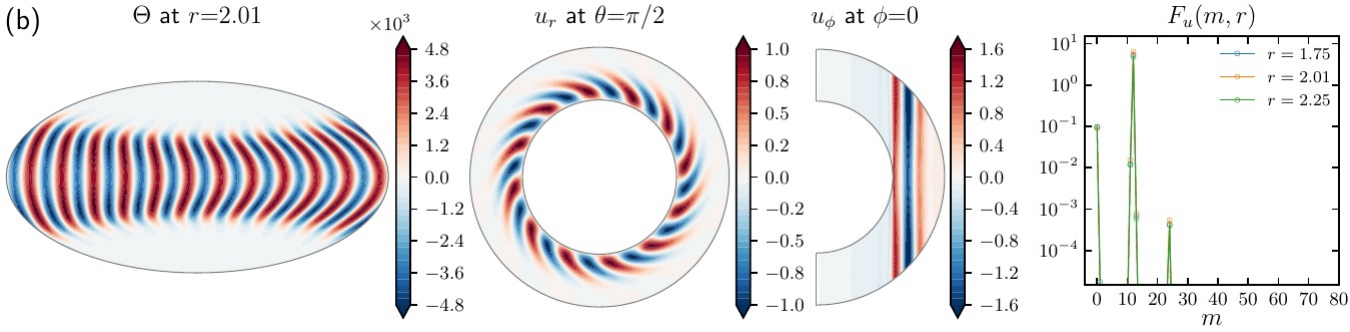}
\caption{Snapshots of the temperature perturbation $\Theta$, radial velocity $u_r$ and zonal velocity $u_\phi$, and the time-averaged kinetic energy spectrum $F_u(m,r)$ defined in \Eq{F_u} for:
(a) $\RaT=3 \times 10^6$ and $\RaC=-5.0 \times 10^5$
(\BlueAst) and (b) $\RaT=2 \times 10^6$ and $\RaC=-3 \times 10^7$ (\GrnCross).}
\label{fig:spiral}
\end{figure}

For $\RaT$ slightly larger than $\Rao$ and $|\RaC|$ sufficiently small---roughly $|\RaC| \lesssim \RaT$, or equivalently $\iRrho \lesssim \tau = 0.1$, the flow consists of spiral columns of small azimuthal scale  and aligned with the rotation axis. The columns are attached to the full circumference of the inner boundary and drift rapidly in the prograde direction. This is essentially identical to the thermal Rossby waves found in pure thermal convection at low $\Pr$ \citep{Zhang92} (we have performed simulations of pure thermal convection at the corresponding parameter values to verify this). An example is shown in \Fig{fig:spiral}(a). We note that $\xi$ has a similar spiral pattern to $\Theta$ but with a much smaller amplitude.

Thermal-like spirals are found at $\RaT = 3 \times 10^6$ in our simulations. They are denoted by the asterisks (\BlueAst) in \Fig{phase5}. \Table{tbl:spirals} gives for each case the dominant azimuthal wavenumber $\mspiral$ and the angular drifting rate $\Omegad$ (in radian per unit time) of the spiral pattern. $\Omegad$ is estimated by tracking the angular displacement of the pattern of $u_r$ on the equatorial plane and the convention is $\Omegad > 0$ for the prograde direction. The spectrum $F_u(m,r)$ has a sharp peak at $m=\mspiral$ as expected, and much weaker subharmonic peaks at $m = 2\mspiral, 3\mspiral$, \dots, etc, see for example \Fig{fig:spiral}(a). The results in \Table{tbl:spirals}, which is for a single $\RaT$, suggest that $\Omegad$ increases weakly with $|\RaC|$ for a given $\RaT$ while $\mspiral$ is largely insensitive to the value of $\RaC$.
\begin{table}
{\centering
\def\arraystretch{1.25}
\begin{tabular}{c|rrrrr|rrrrr}
 & \multicolumn{5}{c|} {thermal-like spirals} & \multicolumn{5}{c} {semi-convective spirals} \\[-1.7ex]
\hline  \\[-4.5ex]
$\RaT$     &   $3 \times\! 10^6$ &   $3 \times\! 10^6$ &   $3 \times\! 10^6$
           &   $3 \times\! 10^6$ &   $3 \times\! 10^6$
           &   $2 \times\! 10^6$ &   $3 \times\! 10^6$ &   $7 \times\! 10^6$
           &   $7 \times\! 10^6$ &   $7 \times\! 10^6$ \\
$|\RaC|$   &   $5 \times\! 10^5$ &   $1 \times\! 10^6$ &   $2 \times\! 10^6$
           &   $3 \times\! 10^6$ & $4.5 \times\! 10^6$
           &   $3 \times\! 10^7$ &   $6 \times\! 10^7$ & $1.2 \times\! 10^8$
           & $1.5 \times\! 10^8$ & $1.8 \times\! 10^8$ \\
$\iRrho$   & 0.017 & 0.033 & 0.067 & 0.1 & 0.15 & 1.5 & 2 & 1.714 & 2.143 & 2.571 \\
$\mspiral$ &   39 &   39 &   39 &   38 &   40 &   12    &   15    &   15    &   14    &   15 \\
$\Omegad$  & 42.1 & 43.3 & 45.8 & 49.8 & 50.6 & $-17.6$ & $-33.9$ & $-56.5$ & $-69.1$ & $-80.4$
\end{tabular}\par}
\caption{Dominant azimuthal wavenumber $\mspiral$ and angular drifting rate (in radian per unit time) $\Omegad$ of the thermal-like spirals in \sect{sec:thermal} and the semi-convective spirals in \sect{sec:sc_spiral}. $\Omegad > 0$ in the prograde direction and $\Omegad < 0$ in the retrograde direction. For comparison, $\Omegad \approx 41.9$ for pure thermal convection at $\RaT = 3 \times 10^6$.}
\label{tbl:spirals}
\end{table}
For the thermal-like spirals, \Fig{NOmega_Energy5}(b) shows that $E_u$ decreases as $|\RaC|$ increases. Thus, the effects of the composition here are to shift the critical $\RaT$ at onset marginally above $\Rao$ and to reduce the kinetic energy of the resulting flow.

Our interpretation is that the thermal-like spirals are thermal Rossby waves whose physics has been modified by the effects of composition \citep{Simitev11}, and they degenerate into the thermal Rossby waves as $\RaC \to 0$. In contrast, the three types of solutions presented in the following \sect{sec:sc_spiral} to \sect{sec:sc_broad} have no counterpart in pure thermal convection. They exist in regions of the $\RaC$--$\RaT$ phase plane where pure thermal convection is impossible.

\subsubsection{Semi-convective spirals}
\label{sec:sc_spiral}

A different type of spiral columns is found when $\RaC$ is near the stability boundary at large $|\RaC|$, more precisely, when $|\RaC|$ is slightly less than the critical value $|\RaChibnd|$ introduced in \Eq{stab_bnd} and $\RaT \gtrapprox \Rao$. These cases are shown as `\GrnCross' in \Fig{phase5}. These spirals exist in a region of the phase plane where $N_0^2 > 0$ and are a `genuine' feature of semi-convection (i.e. flows that would not exist if composition and temperature diffuse at the same rate). Similar to the thermal-like spirals, these semi-convective spirals have a prograde tilt towards the outer boundary. In contrast to the thermal-like spirals, they drift in the retrograde direction. For the values of $(\RaC,\RaT)$ considered here, they have a dominant azimuthal wavenumber of $\mspiral \approx 15$. 
 
We have found semi-convective spirals at five different $(\RaT,\RaC)$, both below and above $\Rao$. \Table{tbl:spirals} summarises their values of $\mspiral$ and $\Omegad$, where $\Omegad < 0$ indicates a retrograde propagation. \FF{fig:spiral}(b) shows an example in a case with $\RaT < \Rao$. Results in \Table{tbl:spirals} suggest that $|\Omegad|$ increases as $(\RaC,\RaT)$ increases along the stability boundary at $|\RaChibnd|$. Moreover, $|\Omegad|$ increases with $|\RaC|$ for a fixed $\RaT$. Similar to the thermal-like spirals, $F_u(m,r)$ has a strong peak at $m = \mspiral$ and weak subharmonic peaks at multiples of $\mspiral$. Not surprisingly for the semi-convective spirals, the amplitude of $\xi$ is larger than that of $\Theta$.

\subsubsection{Narrow-band large-scale semi-convective flows}
\label{sec:sc_m1}

\begin{figure}
\centering
\includegraphics[width=\textwidth]{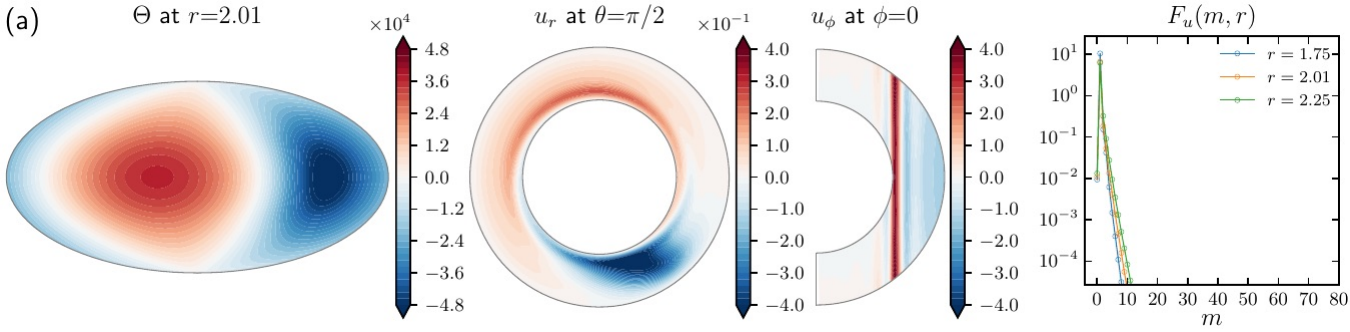}\\
\includegraphics[width=\textwidth]{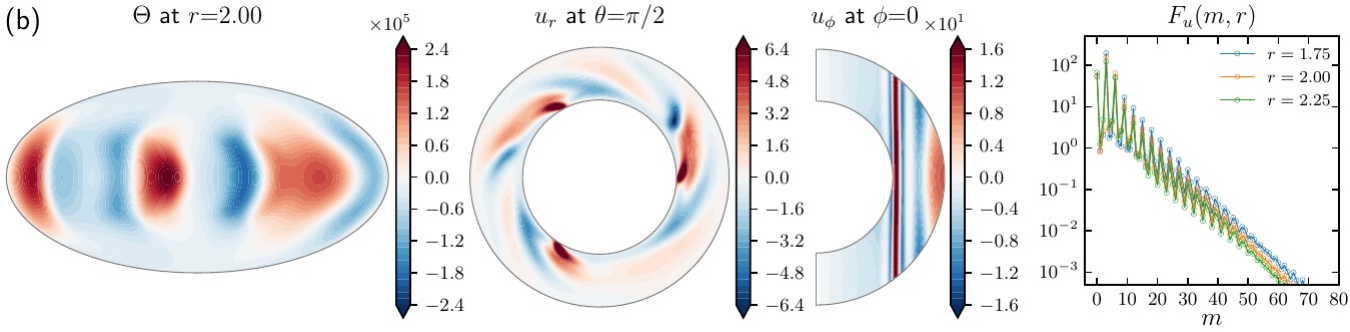}
\caption{Snapshots of the temperature perturbation $\Theta$, radial velocity $u_r$ and zonal velocity $u_\phi$, and the time-averaged kinetic energy spectrum $F_u(m,r)$ defined in \Eq{F_u} for:
(a) $\RaT=4 \times 10^5$ and $\RaC=-3 \times 10^6$ (\RedDia) and (b) $\RaT=2 \times 10^6$ and $\RaC=-1.9 \times 10^7$ (\PurCir).}
\label{fig:sc_large}
\end{figure}

We now discuss the part of the unstable region where $\RaT$ is below and not near $\Rao$, i.e. the lower section of the semi-convective instability tongue. We have conducted two series of simulations in this region at $\RaT=4 \times 10^5$ and $\RaT = 8 \times 10^5$. Only one type of flow pattern is found here, which is represented by the diamonds (\RedDia) in \Fig{phase5} and a typical case is shown in \Fig{fig:sc_large}(a).
All three fields $\V u$, $\Theta$ and $\xi$ have a very large spatial-scale structure. The azimuthal direction is dominated by the single mode of $m=1$, as indicated by the prominent narrow peak in $F_u(m,r)$. This large-scale structure is drifting in the same retrograde direction as the semi-convective spirals but at an extremely slow rate. For the example in \Fig{fig:sc_large}(a), $\Omegad \approx -0.69$ which is much smaller than the values for the spirals in \Table{tbl:spirals}. Apart from the drifting, the pattern remains essentially unchanged over time.

For these large-scale semi-convective flows, we see from \Fig{NOmega_Energy5}(b) that for a fixed $\RaT$, as $|\RaC|$ increases and moves away from the stability boundary at $|\RaClobnd|$, convection starts and the kinetic energy $E_u$ increases. This is despite the intuitive stabilising effect of the composition. $E_u$ eventually reaches a peak, which is always in the region of $N_0^2<0$. Further increase in $|\RaC|$ reduces $E_u$ until convection is inhibited at $\RaC = \RaChibnd$. This is in contrast to the thermal-like spirals where $E_u$ decreases monotonically with increasing $|\RaC|$.

\subsubsection{Broad-band large-scale semi-convective flows}
\label{sec:sc_broad}

For $\RaT \approx \Rao$ and around either side of the boundary $N_0^2=0$ in \Fig{phase5}, we find a different type of large-scale semi-convective flow, which are represented by the circles (\PurCir). These solutions differ from the ones discussed in \sect{sec:sc_m1} in that they are characterised by a broad-band $F_u(m,r)$. An example is given in \Fig{fig:sc_large}(b). Here, while $F_u(m,r)$ has a peak at $m \approx 3$, it also has non-negligible values at a broad range of $m$. Thus, $\V u$, $\Theta$ and $\xi$ all display more complexities. Another difference comparing to the narrow-band large-scale flow in \Fig{fig:sc_large}(a) is that, while the general flow pattern can be visually recognised to be propagating in the retrograde direction, the detailed structure of these solutions fluctuates as the pattern drifts. Therefore we do not attempt to extract a drift rate here.

\subsubsection{Slightly above the onset of pure thermal convection: $\RaT \approx 1.12\Rao$}
\label{sec:aboveRa0}

In this section, we survey a series of simulations at a thermal Rayleigh number just above $\Rao$, namely $\RaT = 3 \times 10^6$, as $\RaC$ varies.

\begin{figure}
\centering
\includegraphics[width=\textwidth]{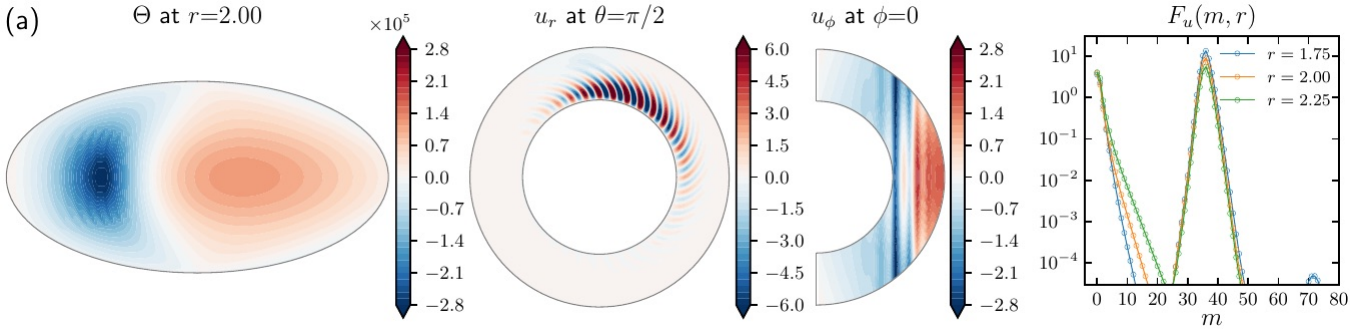}\\
\includegraphics[width=\textwidth]{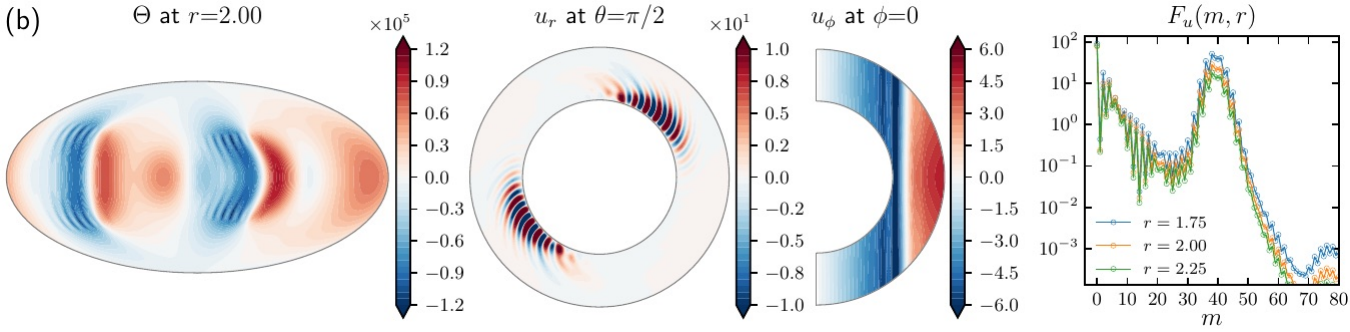}\\
\caption{Snapshots of the temperature perturbation $\Theta$, radial velocity $u_r$ and zonal velocity $u_\phi$, and the time-averaged kinetic energy spectrum $F_u(m,r)$ defined in \Eq{F_u} for:
(a) $\RaT=3 \times 10^6$ and $\RaC=-6.0 \times 10^6$ (\DiaAst) and (b) $\RaT=3 \times 10^6$ and $\RaC=-1.0 \times 10^7$ (\CirAst).}
\label{fig:mix_thermal}
\end{figure}

Since $\RaT > \Rao$, we have thermal Rossby waves at $\RaC=0$. Referring to \Fig{phase5}, for small $|\RaC| \lesssim \RaT$, we find the thermal-like spirals in \sect{sec:thermal}. As $|\RaC|$ increases to the value of $|\RaC|=6 \times 10^6$ indicated by the symbol\,\DiaAst, we find an intriguing behaviour where small-scale thermal-like spirals coexist with and are modulated by a narrow-band large-scale semi-convective flow. The small-scale spirals now only exist in a localised patch, as can be seen in \Fig{fig:mix_thermal}(a). The spirals within the patch propagate rapidly in the prograde direction while the patch itself drifts slowly in the retrograde direction, in accordance with the description in \sect{sec:thermal} and \sect{sec:sc_m1}. The roughly bimodal shape of $F_u(m,r)$ in \Fig{fig:mix_thermal}(a) reflects the structure of the flow.

When $|\RaC|$ increases further, in the neighbourhood of $|\RaC| \approx 1 \times 10^7$, we find that, instead of the narrow-band $m=1$ semi-convective flow, the fast-drifting prograde thermal-like spirals are now modulated by a slow-drifting retrograde broad-band large-scale semi-convective flow. These solutions are denoted by the symbols \CirAst\,in \Fig{phase5}. \FF{fig:mix_thermal}(b) shows the case at $\RaC=-1 \times 10^7$ where the modulation by the broad-band flow results in two localised patches of small-scale spirals. The spirals and the patches drift in opposite directions as expected. The broad-band structure of the modulating semi-convective flow is clearly visible in the spectrum $F_u(m,r)$, so is the peak at $m=40$ for the thermal-like spirals. At even larger $|\RaC|$ where $\iRrho \approx 1$, the effects of the composition become so strong that the thermal-like spirals cannot be sustained and we are left with only the broad-band large-scale semi-convective flow (\PurCir) described in \sect{sec:sc_broad}.

\begin{figure}
\centering
\includegraphics[width=\textwidth]{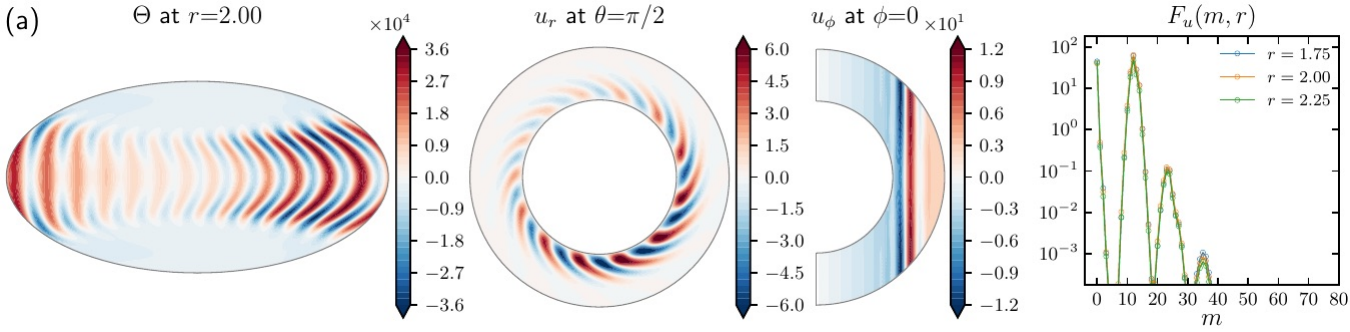}\\
\includegraphics[width=\textwidth]{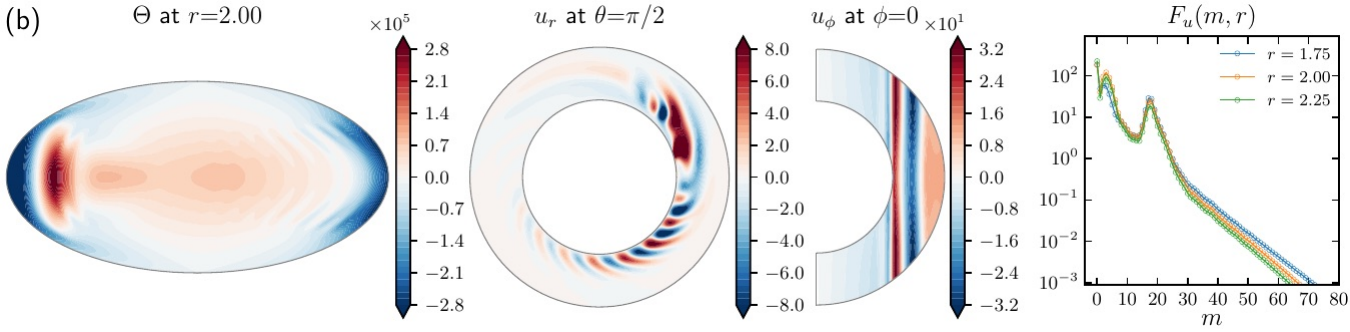}
\caption{Snapshots of the temperature perturbation $\Theta$, radial velocity $u_r$ and zonal velocity $u_\phi$, and the time-averaged kinetic energy spectrum $F_u(m,r)$ defined in \Eq{F_u} for:
(a) $\RaT=3 \times 10^6$ and $\RaC=-5.0 \times 10^7$ (\DiaCross) and (b) $\RaT=3 \times 10^6$ and $\RaC=-4.5 \times 10^7$ (\CirCross).}
\label{fig:mix_sc}
\end{figure}

We now switch direction and examine the flow patterns that arise when $|\RaC|$ moves away from the stability boundary at $|\RaChibnd|$ to lesser values, and it is remarkable how the situation mirrors that when $|\RaC|$ increases from small values at the other end. In \sect{sec:sc_spiral}, we have already discussed the semi-convective spirals found near the stability boundary at $\RaC \approx \RaChibnd$. As $|\RaC|$ decreases from $|\RaChibnd|$, at $\RaC = -5.0 \times 10^7$, the system becomes a superposition of semi-convective spirals and a narrow-band large-scale semi-convective flow (denoted by the symbol \DiaCross). Then at $\RaC = -4.5 \times 10^7$, we find semi-convective spirals embedded in a broad-band large-scale semi-convective flow (shown as \CirCross\,in \Fig{phase5}). These two cases are displayed in \Fig{fig:mix_sc}.
The spirals are localised in both cases with the pattern being somewhat irregular for $\RaC = -4.5 \times 10^7$. The spectrum $F_u(m,r)$ clearly shows the difference in the two large-scale embedding flows. Both the semi-convective spirals and the large-scale semi-convective flow drift in the retrograde direction but at a different speed. As $|\RaC|$ decreases further, the semi-convective spirals disappear as we arrive at the region near $N_0^2=0$ where only broad-band large-scale semi-convective flows (\PurCir) are found.

From the discussion above, the emerging picture is that for $\RaT$ slightly above $\Rao$, the system at small $|\RaC|$ is almost indistinguishable from pure thermal convection whereas at large $|\RaC|$, we have genuine semi-convective flows. There is then a range of intermediate $|\RaC|$ when the two types of flow coexist and interact weakly.

\subsubsection{Upper end of the semi-convective instability tongue: $\RaT \approx 0.74\Rao$}
\label{sec:mixed_sc}

\begin{figure}
\centering
\includegraphics[width=\textwidth]{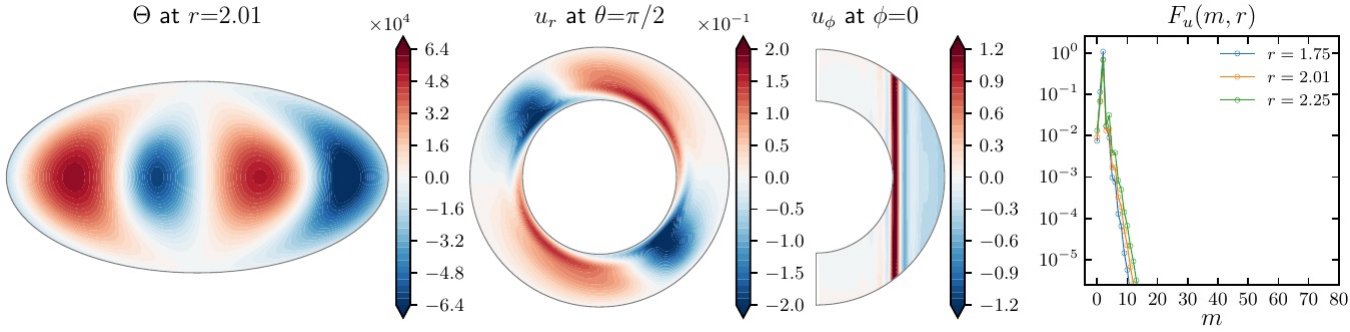}
\caption{Snapshots of the temperature perturbation $\Theta$, radial velocity $u_r$ and zonal velocity $u_\phi$, and the time-averaged kinetic energy spectrum $F_u(m,r)$ defined in \Eq{F_u} for $\RaT=2 \times 10^6$ and $\RaC=-2.5 \times 10^6$ (\thinDia).}
\label{fig:sc_m2}
\end{figure}

We now turn to the situation just below $\Rao$ at $\RaT = 2 \times 10^6$. \FF{phase5} shows that as $\RaC$ varies, the flow morphology evolves in essentially the same way as at $\RaT = 3 \times 10^6 > \Rao$, but with one exception: no thermal-like spirals are found here since $\RaT$ is below $\Rao$. The thin diamonds (\thinDia) at $\RaC = -2.5 \times 10^6$ and $\RaC = -3.4 \times 10^6$ represent a minor variation to the narrow-band large-scale semi-convective flows of \sect{sec:sc_m1} in that the dominant mode is $m=2$ instead of $m=1$, as shown in \Fig{fig:sc_m2} for $\RaC=-2.5 \times 10^6$. There appears to be a competition between the two modes at early time before the system eventually selected the $m=2$ mode.

\subsubsection{Complex nonlinear behaviour at $\RaT \approx 2.6\Rao$ }

\begin{figure}
\centering
\includegraphics[width=\textwidth]{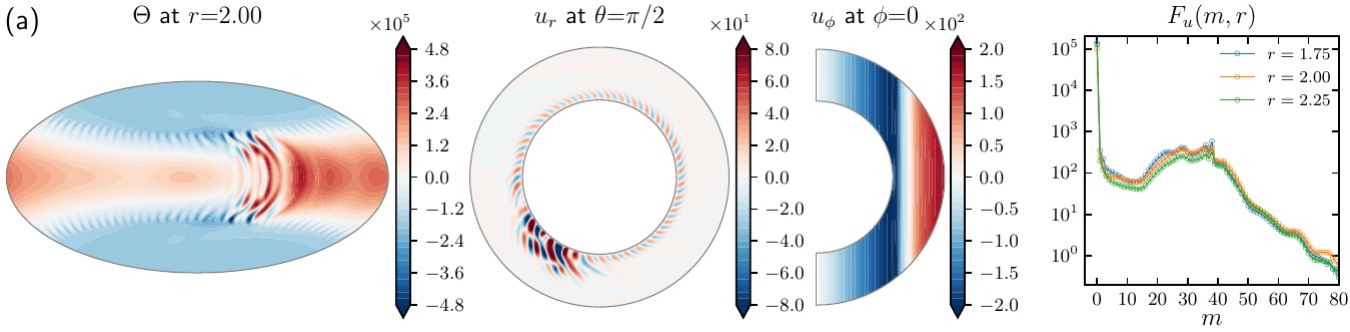}\\
\includegraphics[width=\textwidth]{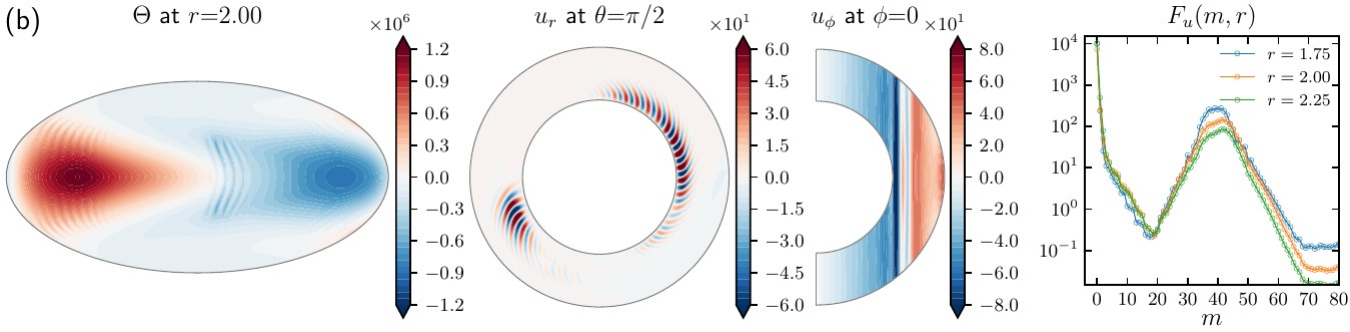}
\caption{Snapshots of the temperature perturbation $\Theta$, radial velocity $u_r$ and zonal velocity $u_\phi$, and the time-averaged kinetic energy spectrum $F_u(m,r)$ defined in \Eq{F_u} for:
(a) $\RaT=7 \times 10^6$ and $\RaC=-5.0 \times 10^5$ (\OrgTri) and (b) $\RaT=7 \times 10^6$ and $\RaC=-7.0 \times 10^7$ (\DiaAst).}
\label{fig:large_RaT}
\end{figure}

While the behaviour of the system at high $\RaT$ is not the main focus of the present paper, we briefly describe the case of $\RaT = 7 \times 10^6$ which is moderately above $\Rao.$ \FF{NOmega_Energy5} shows that, unlike the cases at lower $\RaT$, the kinetic energy decreases monotonically with increasing $|\RaC|$. The top row of symbols in \Fig{phase5} indicate the flow patterns observed at different $\RaC$. At small $|\RaC|$ where $N_0^2<0$, we find heavily distorted spirals (\OrgTri) instead of the regular thermal-like spirals, suggesting the nonlinear interaction between different modes is important. An example at $\RaC=-5.0 \times 10^5$ is given in \Fig{fig:large_RaT}(a). The fairly shallow spectrum $F_u(m,r)$ with a plateau about $m=30$ is consistent with the irregular flow pattern displayed.
At the value of $\RaC$ where $N_0^2=0$, the system consists of thermal-like spirals coexisting with a narrow-band semi-convective flow (\DiaAst), similar to the situation shown in \Fig{fig:mix_thermal}(a) for a smaller $\RaT$, albeit here the peak of $F_u(m,r)$ at high $m$ is broader  and the flow is slightly more irregular, see \Fig{fig:large_RaT}(b). Then, at larger $|\RaC|$ where $N_0^2$ becomes slightly positive, the thermal-like spirals are embedded in a broad-band flow and exhibit `bursting' behaviour---its amplitude oscillates between negligible and large values  (\CirsAst\,). Finally, at large $|\RaC|$ up to the stability boundary at $|\RaChibnd|$, we have semi-convective spirals (\GrnCross), similar to the cases of $\RaT \approx \Rao$.

\subsection{Discussions}

Having described in details the structure of the phase plane (\Fig{phase5}), we now highlight several interesting observations in our simulations. At $\Ek=10^{-5}$, the flows in all the cases reported in this section exhibit a clear columnar structure, exemplified by the meridional sections of $u_\phi$ shown in \Fig{fig:spiral} to \Fig{fig:large_RaT}. We also find that, based on the cases examined here, all the semi-convective features (spirals in \sect{sec:sc_spiral} and large-scale flow in \sect{sec:sc_m1} and \sect{sec:sc_broad}) propagate in the retrograde direction. On the contrary, the thermal-like spirals are propagating in the prograde direction, similarly to the spiral columns in pure thermal convection at low $\Pr$ \citep{Zhang92}.

Pure thermal convection is only possible when $N_0^2 < 0$. Indeed, at $\RaT = 3 \times 10^6$, thermal-like spirals exist only when $N_0^2 < 0$. So it is somewhat unexpected that at the larger $\RaT = 7 \times 10^6$, we find thermal-like spirals (coexisting with a large-scale semi-convective flow) in the region of $N_0^2 > 0$ (\DiaAst\,and \CirsAst\,). It appears that at larger $\RaT$, the presence of a strong stabilising composition gradient enables the system to sustain these modified thermal Rossby waves even when $N_0^2 > 0$. For the semi-convective flows, it is not clear whether the boundary of $N_0^2 = 0$ holds any significance. As can be seen in \Fig{phase5}, for the low Rayleigh numbers considered in this study, semi-convective flows exist when $N_0^2 < 0$ as well as when $N_0^2 > 0$, with no noticeable transition at $N_0^2 = 0$.

In \sect{sec:aboveRa0}, we describe the situation where thermal-like spirals coexists with a large-scale semi-convective flow (\DiaAst\,and \CirAst). We emphasise that there are weakly nonlinear interactions between the two components. For example, for the cases shown in \Fig{fig:mix_thermal}, rather than a simple superposition, the thermal-like spirals are localised only inside the cold and light patches ($\Theta<0$, $\xi<0$) of the large-scale semi-convective flow. They are not found inside the hot and heavy patches. The spectrum $F_u(m,r)$ also evinces this interaction: the two peaks at low $m$ and high $m$ in \Fig{fig:mix_thermal} are broader than the corresponding ones in \Fig{fig:spiral}(a) and \Fig{fig:sc_large}.

\begin{figure}
\centering
\includegraphics[width=\textwidth]{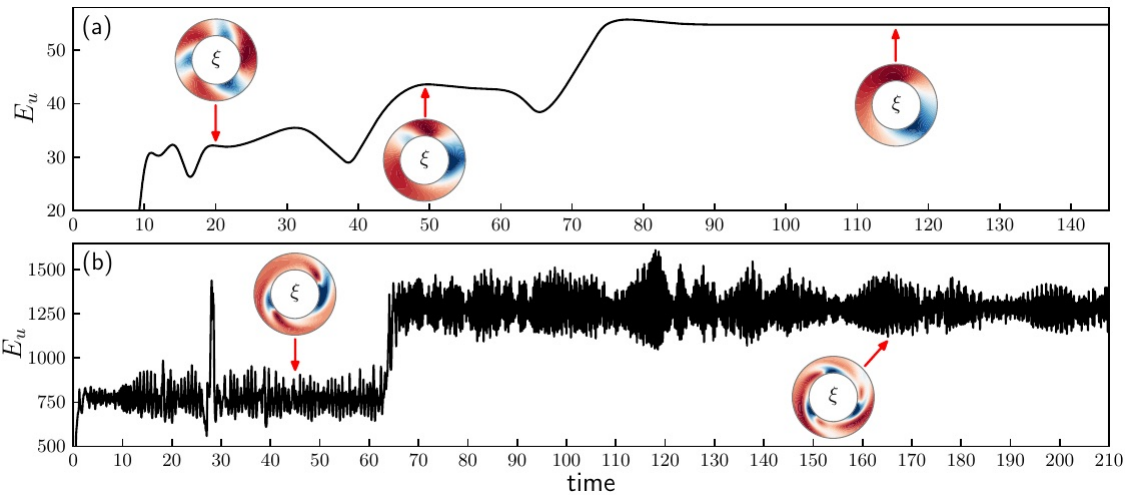}
\caption{Time evolution of the kinetic energy $E_u(t)$ defined in \Eq{KE} for (a) $\RaT = 2 \times 10^6$ and $\RaC = -4 \times 10^6$ and (b) $\RaT = 2 \times 10^6$ and $\RaC = -1.9 \times 10^7$. In both cases, sharp jump in $E_u(t)$ is associated with a shift in the dominated azimuthal wavenumber as can be seen here in the equatorial sections of the composition perturbation $\xi$ at different time instances.}
\label{m_evolve}
\end{figure}

In \sect{sec:mixed_sc}, for $\RaT = 2 \times 10^6$, we mention two cases of predominantly $m=2$ semi-convective flow (\thinDia). They are at odds with the trend in that part of the semi-convective instability tongue. While we have generally run our simulations in a statistically steady state for a long time  (about $O(10)$ to $O(10^2)$ viscous diffusion time) compared to the slow time scales in the system, it is hard to know whether the system has truly settled. We demonstrate this point in \Fig{m_evolve} by plotting the timeseries of the kinetic energy $E_u(t)$ for (a) $(\RaT,\RaC)=(2 \times 10^6,-4 \times 10^6)$ and (b) $(\RaT,\RaC)=(2 \times 10^6,-1.9 \times 10^7)$, see also \Fig{fig:sc_large}(b) for this case. 
In both cases, $E_u(t)$ appears to have attained a statistically steady value only for it to suddenly increases rapidly at several time instances. Each of these jumps is accompanied by a change in the flow structure. In \Fig{m_evolve}(a), the dominant azimuthal wavenumber decreases from $m=3$ to $m=2$ and then finally to $m=1$, as shown by the equatorial section of the composition perturbation $\xi$. On the other hand, in \Fig{m_evolve}(b), it increases from $m=2$ to $m=3$. 

\begin{figure}
\centering
\includegraphics[width=\textwidth]{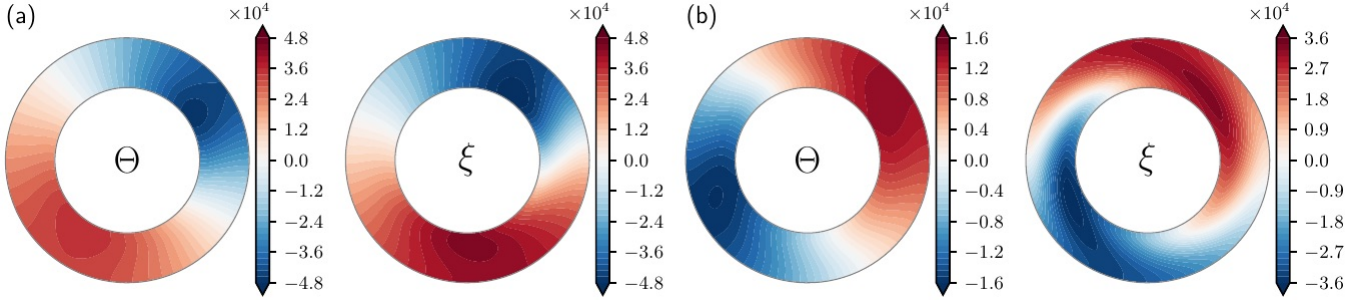}
\caption{(a) Equatorial sections of temperature perturbation $\Theta$ and composition perturbation $\xi$ for $\RaT=8 \times 10^5$ and $\RaC=-1.3 \times 10^6$. (b) Same as (a) but for $\RaT=8 \times 10^5$ and $\RaC = -1 \times 10^7$ showing the distortion in $\xi$ as compared to (a).}
\label{Theta_xi_disc}
\end{figure}

Although $\Theta$ and $\xi$ often have a similar pattern, we point out a subtle difference between the two in the $m=1$ semi-convective flow (\RedDia) discussed in \sect{sec:sc_m1}. When $\iRrho \ll 1$, both $\Theta$ and $\xi$ vary weakly with $r$. For example, \Fig{Theta_xi_disc}(a) shows $\Theta$ and $\xi$ on the equatorial plane for a case with $\iRrho \approx 0.16$. As $\iRrho$ increases, while $\Theta$ remain weakly dependent on $r$, $\xi$ starts to develop a spiral distortion which increases with increasing $\iRrho$. \FF{Theta_xi_disc}(b) illustrates this with a case of $\iRrho = 1.25$.

\section{Semi-convection in a Busse annulus and the $\beta$-plane approximation}
\label{sec:bplane}

The numerical results in \sect{sec:Ek5} can be understood qualitatively by considering semi-convection in a rapidly rotating cylindrical annulus with inclined top and bottom boundaries \citep{Busse70}. Such a configuration is sometimes known as the Busse annulus and is an idealised model for the region outside the tangent cylinder of a spherical shell \citep{Busse02a}. It captures two pieces of important physics in the rotating spherical geometry: rotation and the sloping outer boundary of a spherical shell. Pure thermal convection in a Busse annulus had been studied analytically \citep[e.g.][]{Busse86a,Busse86b}, numerically \citep[e.g.][]{Brummell93,Chen02,Rotvig06} and experimentally \citep[e.g.][]{Busse74,Busse97}. Important features found in the spherical geometry, such as the thermal Rossby waves, have been reproduced and analysed in this cylindrical configuration \citep{Pino00,Pino01}. \cite{Busse02b} adapted this approach to study the onset of double-diffusive convection in the Earth's outer core and performed an asymptotic analysis of the linear stability problem as $\Le \to \infty$. \cite{Simitev11} was the first to solve the linear problem for general parameter values and presented the neutral curves for selected azimuthal wavenumbers. His results include all three regimes of double-diffusive convection although the coverage of semi-convection is limited. Here we consider a wide range of Rayleigh numbers in the semi-convection regime to delineate the peculiar shape of the overall neutral curve obtained by optimising over wavenumbers. Importantly, we partition the instability regions according to their physical origin which sheds light on the results shown in \Fig{phase5}.

\subsection{Semi-convection in a Busse annulus}

\begin{figure}
\centering
\includegraphics[width=0.837\textwidth]{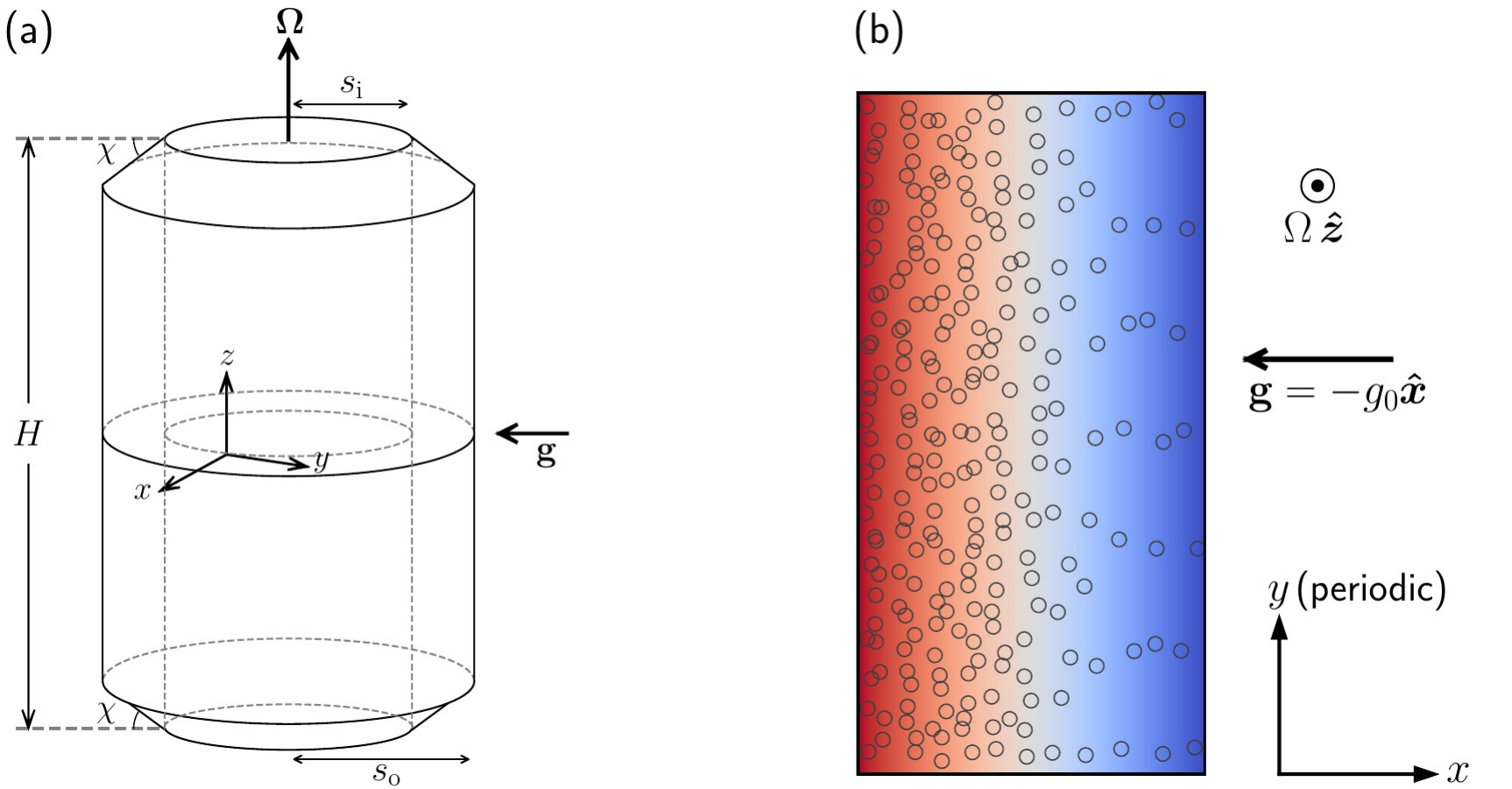}
\caption{(a) The Busse annulus. (b) Semi-convection on a $\beta$-plane. Circles represent a heavy element. Red indicates high temperature and blue is low temperature.}
\label{annulus}
\end{figure}

We again consider semi-convection described by \Eq{model} but now the domain is a rotating cylindrical annulus of inner radius $s_{\rm i}$ and outer radius $s_{\rm o}$ as shown in \Fig{annulus}(a). We assume the annulus is thin in the sense that the thickness $D_1 \equiv s_{\rm o} - s_{\rm i} \ll s_{\rm i}$. The top and bottom boundaries of the annulus are inclined at a constant angle $\chi$ and the height of the annulus at the inner wall is $H$.
We assume the gravitational force has a constant magnitude $g_0$ and is pointing towards the inner cylinder:
\begin{equation}
\V g = -g_0 \unit s.
\end{equation}
Above, $\unit s$ is the unit vector in the radial direction $s$ of the cylindrical coordinate $\V x = (s,\phi,z)$, $\phi$ being the azimuthal direction and $z$ the vertical direction.

Impenetrable and stress-free conditions are assumed for the velocity at all boundaries. For mathematical convenience of the analysis in this section, instead of the fixed gradient conditions used in our spherical shell simulations, we employ the Dirichlet condition for the temperature and composition on the cylindrical walls with $\Delta T = T(s_{\rm o}) - T(s_{\rm i}) < 0$ and $\Delta C = C(s_{\rm o}) - C(s_{\rm i}) < 0$. Assuming rapid rotation and $H \gg D_1$, the precise conditions for $T$ and $C$ at the top and bottom boundaries are unimportant; the key requirement is that the equilibrium profiles $\basic T(s)$ and $\basic C(s)$ have approximately constant gradients \citep{Busse86a,Busse86b,Simitev11}. Here, for a thin annulus, we can assume the prescribed values of $T$ and $C$ at the boundaries result in the approximately linear profiles:
\begin{subequations}
\begin{align}
\basic T(s) &\approx \basic T(s_{\rm i}) - \frac{|\Delta T|}{D_1} (s - s_{\rm i} ), \\
\basic C(s) &\approx \basic C(s_{\rm i}) - \frac{|\Delta C|}{D_1} (s - s_{\rm i} ).
\end{align}
\end{subequations}
With $\basic T$ and $\basic C$ satisfying the same boundary conditions as $T$ and $C$ respectively, we have $\Theta=0$ and $\xi=0$ at the boundaries.

Using the same units as in \sect{sec:non-dim} except for $\Theta$ and $\xi$, whose units are now $\nu^2/(g_0 \alphaT D_1^3)$ and $\nu^2/(g_0 \alphaC D_1^3)$ respectively, the non-dimensional equations governing semi-convection in the Busse annulus are:
\begin{subequations}
\begin{align}
\pp{\V u}t + (\V u \cdot \nabla) \V u + \frac2{\Ek} \unit z \times \V u &= -\nabla \Pi' + (\Theta - \xi) \unit s + \nabla^2 \V u,
\label{annulus_model1} \\
\nabla \cdot \V u &= 0, \\
\pp{\Theta}t + \V u \cdot \nabla \Theta &= \frac{\RaT}{Pr} u_s + \frac1{Pr} \nabla^2 \Theta,
\label{annulus_model2} \\
\pp{\xi}t + \V u \cdot \nabla \xi &= \frac{|\RaC|}{Sc} u_s + \frac1{Sc} \nabla^2 \xi.
\label{annulus_model3}
\end{align}
\label{annulus_model}%
\end{subequations}
The definitions of the dimensionless numbers are the same as in \Eq{nondimnum} except for the Rayleigh numbers:
\begin{equation}
\RaT = \frac{g_0 \alphaT D_1^3 |\Delta T|}{\nu \kappaT}, \qquad \RaC = -\frac{g_0 \alphaC D_1^3 |\Delta C|}{\nu \kappaC}.
\end{equation}
Nonetheless, we use the same symbols for the Rayleigh numbers in both the spherical and the cylindrical geometry. It will be clear from the context which definitions are being referred to. From \Eq{annulus_model1}, we obtain the equation for the vertical vorticity $\zeta = \unit z \cdot \curl \V u$:
\begin{equation}
\pp{\zeta}t + \V u \cdot \nabla \zeta - \V\omega \cdot \nabla u_z - \frac2{\Ek}\pp{u_z}z = - \frac1s \pp{}\phi (\Theta - \xi) + \nabla^2 \zeta.
\label{vort_eq}
\end{equation}

\subsection{The $\beta$-plane approximation}

Following \cite{Busse86a} and \cite{Busse86b}, a thin Busse annulus can be reduced to a two-dimensional system in the limit of rapid rotation. For $D_1 \ll s_{\rm i}$, it is a good approximation to replace the cylindrical coordinates with the Cartesian system $(x,y,z)$ shown in \Fig{annulus}(a). The horizontal coordinates in the two systems are related by $x = s - s_{\rm i} \in [0,1]$ and $y = s_{\rm i} \phi \in [0, 2\pi s_{\rm i})$. In the limit of $\Ek \to 0$, the velocity at the leading order is geostrophic with $\partial \V u/\partial z = 0$ and a streamfunction $\psi(x,y)$ can be introduced:
\begin{equation}
u_x(x,y) = -\pp{\psi}y, \qquad u_y(x,y) = \pp{\psi}x, \qquad \zeta(x,y) = \nabla^2\psi.
\end{equation}
Moreover, $\partial_z\Theta = 0$ and $\partial_z\xi = 0$. Assuming the inclination angle is small such that $\tan\chi \ll 1$, averaging \Eq{vort_eq}, \Eq{annulus_model2} and \Eq{annulus_model3} (with $u_s \to u_x$) over $z$ yields \citep{Busse02b,Simitev11}:
\begin{subequations}
\begin{align}
\pp{}t \nabla^2\psi + J(\psi,\nabla^2\psi) - \beta \pp{\psi}y
&= - \pp{}y (\Theta - \xi) + \nabla^4 \psi, \\
\pp{\Theta}t + J(\psi,\Theta) &= -\frac\RaT{\Pr}\, \pp{\psi}y + \frac1{\Pr} \nabla^2 \Theta, \\
\pp{\xi}t + J(\psi,\xi) &= -\frac{|\RaC|}{\Sc}\, \pp{\psi}y + \frac1{\Sc} \nabla^2 \xi.
\end{align}
\label{bplane_model}%
\end{subequations}
The Jacobian is defined as $J(A,B) = \partial_x A\, \partial_y B - \partial_y A\, \partial_x B$ and the dimensionless parameter
\begin{equation}
\beta = 4 \frac {D_1}H \frac{\tan\chi}\Ek.
\label{beta_def}
\end{equation}
\EE{bplane_model} describes semi-convection on a $\beta$-plane, illustrated by the schematics in \Fig{annulus}(b). Gravity is pointing in the $-\unit x$ direction and $\basic T(x)$ and $\basic C(x)$ decrease with increasing $x$. The system is periodic in the $y$-direction. In the $x$-direction, the boundary conditions are:
\begin{equation}
\psi = \ppn \psi x = \Theta = \xi = 0 \quad \text{at} \quad x=0,1.
\end{equation}

\subsection{Linear stability analysis}

Following \cite{Simitev11}, we perform a linear stability analysis of the $\beta$-plane system \Eq{bplane_model}. Dropping the Jacobian terms, the linearised version of \Eq{bplane_model} has a solution of the form:
\begin{subequations}
\begin{align}
\psi(x,y,t) &= \hat\psi \sin(p x) e^{\ii q y} e^{\lambda t}, \\
\Theta(x,y,t) &= \hat\Theta \sin(p x) e^{\ii q y} e^{\lambda t}, \\
\xi(x,y,t) &= \hat\xi \sin(p x) e^{\ii q y} e^{\lambda t},
\end{align}
\label{linsoln}%
\end{subequations}
where $\hat\psi, \hat\Theta, \hat\xi$ are constant amplitudes and
\begin{equation}
p=n_x \pi, \quad q=n_y/s_{\rm i},
\label{def_pq}
\end{equation}
$n_x,n_y$ being integers. The complex growth rate is $\lambda = \sigma + \ii \omega$ where $\sigma,\omega$ are real. The solvability condition for the amplitudes gives the following equation for $\lambda$ at a given set of model parameters $(\RaT,\RaC,\beta,\Pr,\Sc)$ and wavenumber $(p,q)$:
\begin{multline}
\lambda^3 + \bigg( \frac{ 1+ \Pr + \tau}{\Pr} \kh^2  +  \frac{\ii \beta q}{\kh^2} \bigg) \lambda^2
+ \bigg[ \frac{\Pr + \tau (1 + \Pr)}{\Pr^2} \kh^4 + \frac{\tau |\RaC| - \RaT}{\Pr} \frac{q^2}{\kh^2} 
+ \ii \beta q \frac{1+\tau}{\Pr} \bigg] \lambda \\
+ \frac\tau{\Pr^2} \big[\, \kh^6 + (|\RaC| - \RaT) q^2 + \ii \beta q \kh^2 \big] = 0,
\label{lamb_eq}
\end{multline}
where $\kh^2 = p^2 + q^2$. As in previous sections, we are interested in stability properties on the $\RaC$--$\RaT$ plane, hence, we write $\lambda(p,q;\RaC,\RaT)$ by suppressing the other model parameters in the notation for clarity. The cubic equation (\ref{lamb_eq}) can be solved analytically and generally has three roots $\lambda_\mu = \sigma_\mu + i \omega_\mu$ which we label with the index $\mu = 1,2,3$. Significantly, in the present work, we classify the roots into three branches according to their signed frequency:
\begin{equation}
\omega_1 < \omega_2 < \omega_3.
\end{equation}

\subsubsection{Maximum growth rate}

We first obtain the maximum growth rate $\sigmamax_\mu$ for each branch separately by optimising over $(p,q)$, i.e.
\begin{gather}
\sigmamax_\mu(\RaC,\RaT) = \max_{p,q} \big\{ \sigma_\mu(p,q;\RaC,\RaT) \big\}
= \sigma_\mu(p_\mu^*,q_\mu^*\,;\RaC,\RaT),
\label{sigmamax_mu} \\
\omega_\mu^*(\RaC,\RaT) = \omega_\mu(p_\mu^*,q_\mu^*;\RaC,\RaT),
\label{omega_mu}
\end{gather}
where $(p_\mu^*,q_\mu^*)$ denotes the optimal wavenumber and  $\omega_\mu^*$ is the corresponding optimal frequency. For all the results presented in the following sections, we find that $\sigmamax_2 < 0$.

For a given pair of Rayleigh numbers $(\RaC,\RaT)$, the growth rate $\sigmamax$, wavenumber $(p^*,q^*)$ and frequency $\omega^*$ of the overall most unstable mode are given by:
\begin{gather}
\sigmamax(\RaC,\RaT) = \max_\mu \big\{ \sigmamax_\mu \big\} = \sigmamax_{\mu^*},
\label{def:sigmamax} \\
(p^*,q^*) = (p^*_{\mu^*},q^*_{\mu^*})\quad \text{and} \quad \omega^* = \omega^*_{\mu^*},
\label{crit_freq_pq}
\end{gather}
where $\mu^*$ indicates the branch to which the most dangerous mode belongs. The region of instability in the $\RaC$--$\RaT$ plane is then specified by $\sigmamax(\RaC,\RaT) > 0$.

\subsubsection{Neutral curves}

In addition to $\sigmamax_\mu(\RaC,\RaT)$ which spans the $\RaC$--$\RaT$ plane, we also trace the neutral curves on which $\sigmamax_\mu = 0$. We do this for the two branches $\mu=1,3$ that have growing solutions. To this end, we substitute $\sigma = 0$ into \Eq{lamb_eq}. The real and imaginary part of the resulting equation are, respectively,
\begin{subequations}
\begin{gather}
\big[ \Pr (1+\Pr+\tau) \kh^2\, \big] \omega^2 + \big[ (1+\tau)\Pr\beta q\,\big] \omega - \tau \big[ \kh^6 + (|\RaC| - \RaT) q^2 \big] = 0,
\label{real_eq} \\
(\Pr^2 \kh^2)\, \omega^3 + (Pr^2 \beta q)\, \omega^2 - \big[ \Pr\, q^2 \big(\tau |\RaC| - \RaT \big)  + (\Pr + \tau \Pr + \tau) \kh^6\, \big] \omega - \tau \beta \kh^4 q = 0.
\label{imag_eq}
\end{gather}
\label{re_im_eq}%
\end{subequations}
We regard \Eq{re_im_eq} as a pair of simultaneous equations for the unknowns $(\RaT,\omega)$. It can be solved analytically and the real roots $\RaTc(p,q;\RaC)$ at different $\RaC$ constitute the neutral curves for mode $(p,q)$ on the $\RaC$--$\RaT$ plane. Note that at a given $\RaC$ and $(p,q)$, \Eq{re_im_eq} may have one or three real roots, each being associated with the $\mu=1$ or the $\mu=3$ branch. Thus we first need to identify the branch $\mu$ of the roots, and then by optimising over $(p,q)$ for each $\mu$, the two neutral curves are constructed. From this discussion, we anticipate that at those values of $\RaC$ where \Eq{re_im_eq} has three real roots, one of the two neutral curves is double-valued \citep{Simitev11}. We shall see that it turns out to be the one for $\mu=3$.

\subsection{Results at strong rotation}

We now present linear stability results for semi-convection in the Busse annulus at large $\beta$, which corresponds to strong rotation, and use them to qualitatively explain the numerical results in \sect{sec:Ek5}. We choose $\beta = 1.5 \times 10^5$, which crudely corresponds to a cylindrical annulus of aspect ratio $D_1/H=0.5$ situated just outside the tangent cylinder (thus $s_{\rm i} = \ri$) and rotating at $\Ek=10^{-5}$. The inclination angle is estimated by $\tan\chi=s_{\rm i}/(\ro^2 - s_{\rm i}^2)^{1/2}$. We fix $\Pr=0.3$ and $\tau=0.1$, the same values given at the end of \sect{sec:non-dim} for the spherical system.

\FF{fig:max_sigma}(a) shows the maximum growth rate $\sigmamax$ as a function of the Rayleigh numbers $(\RaC,\RaT)$. Maximisation in \Eq{sigmamax_mu} over the wavenumbers $(p,q)$, defined in \Eq{def_pq}, is done over the range $n_x \in [1,100]$ and $n_y \in [1,600]$.
\begin{figure}
\centering
\includegraphics[width=0.84\textwidth]{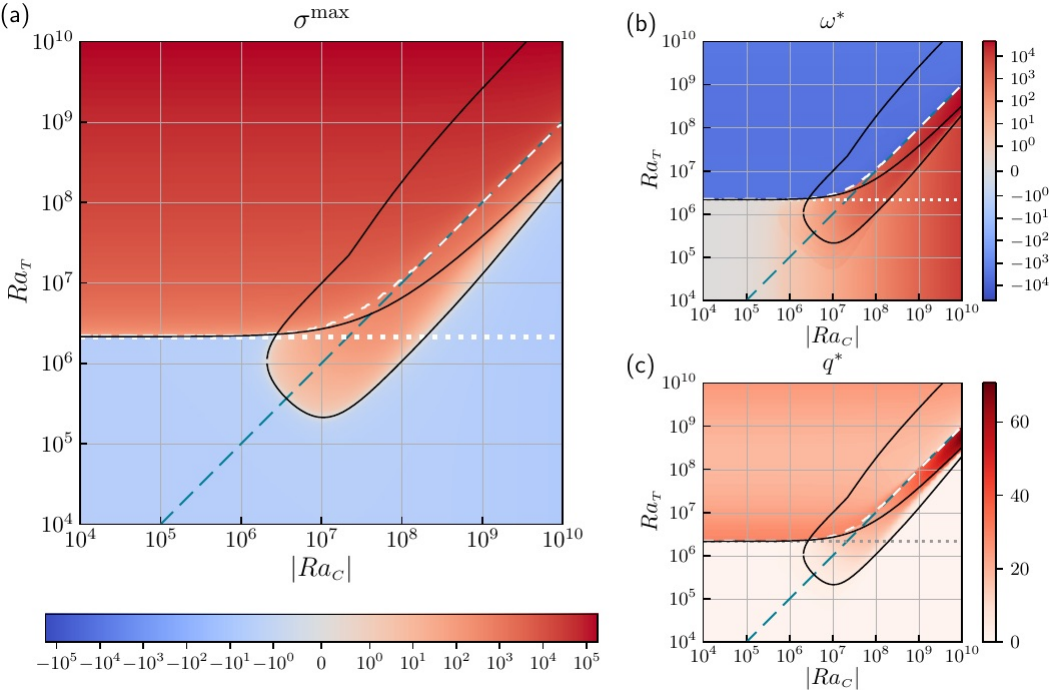}\\
\caption{Linear stability of semi-convection on a $\beta$-plane with $\Pr=0.3$, $\tau=0.1$ and $\beta=1.5 \times 10^5$: (a) the maximum growth rate $\sigmamax$ in \Eq{def:sigmamax}, (b) the critical frequency $\omega^*$ and (c) the critical wavenumber $q^*$, both defined in \Eq{crit_freq_pq}. The long dashed line represents $N_0^2=0$ and the dotted line is the critical Rayleigh number for pure thermal convection $\Raob$ given by \Eq{def:Raob}. The solid curves are the neutral curves of the modified thermal-Rossby mode and the semi-convective mode (discussed in \sect{bplane_modes}) showing a region in which both modes are unstable. The most unstable mode is the modified thermal-Rossby mode above the short dashed line and the semi-convective mode below it.}
\label{fig:max_sigma}
\end{figure}
It is clear that the region of linear instability where $\sigmamax > 0$ has similar features as the unstable region of the spherical system shown in \Fig{phase5}, particularly, the presence of growing solutions in the region of $N^2 > 0$ and the existence of an instability tongue extending below $\RaT = \Raob$, where
\begin{equation}
\Raob = \min_{p,q} \bigg\{ \frac{\kh^6}{q^2} + \frac{\beta^2}{\kh^2} \frac{\Pr^2}{(1 + \Pr^2)} \bigg\}
\label{def:Raob}
\end{equation}
is the critical Rayleigh number for pure thermal convection on a $\beta$-plane \citep{Busse86a}. 

Inside the instability tongue, \Fig{fig:max_sigma}(b) shows that the most unstable mode has frequency $\omega^* > 0$ indicating retrograde motion, and \Fig{fig:max_sigma}(c) shows that $q^*$, which corresponds to $m$ in the spherical system, is generally small. Specifically, we find that the gravest mode $q^* = 1/s_{\rm i} \approx 1$ occupies a large part of the instability tongue and larger values of $q^* \in [2,10]$ appears in the upper part of the tongue where $\RaT \approx \Raob$. This is fairly similar to the situation in the semi-convective instability tongue of the spherical system shown in \Fig{phase5} where retrograde large-scale flow dominates. For the wavenumber $p^*$, within the range investigated here, we find $p^*=\pi$ for all Rayleigh numbers---an assumption made in \cite{Busse02b} and \cite{Simitev11}.

For $\RaT$ slightly above $\Raob$, we see in \Fig{fig:max_sigma}(b) that the critical frequency switches from $\omega^* < 0$ at small $|\RaC|$ to $\omega^* > 0$ at large $|\RaC|$. For small $|\RaC|$, $q^* \approx 30$ as shown in \Fig{fig:max_sigma}(c). These high-$q$ modes are the $\beta$-plane counterparts of the prograde thermal-like spirals in \sect{sec:thermal}. At large $|\RaC|$ (but away from the stability boundary), the most unstable modes have $q^* \approx 15$ which correspond to the retrograde semi-convective spirals of \sect{sec:sc_spiral}. We note that $q^*$ drops sharply towards its smallest possible value of $1/s_{\rm i}$ as the stability boundary at large $|\RaC|$ is approached. By contrast, in our nonlinear simulations of the spherical system, for $\RaT \gtrsim \Rao$ and large $|\RaC|$, we only find semi-convective spirals with $m \approx 15$. The reason for this discrepancy is a subject of future investigation.

\subsubsection{Modified thermal-Rossby mode and semi-convective mode}
\label{bplane_modes}

Recalling that $\sigmamax$ is the maximum over the individual growth rates $\sigmamax_\mu$ of the two branches $\mu=1,3$, we can  gain further insights by separately examining $\sigmamax_1$ and $\sigmamax_3$. \FF{sigmamax13}(a)--(c) show, respectively, $\sigmamax_1$, $\omega_1^*$ and $q_1^*$ as functions of Rayleigh numbers together with the neutral curve as a black solid line.
\begin{figure}
\centering
\includegraphics[width=\textwidth]{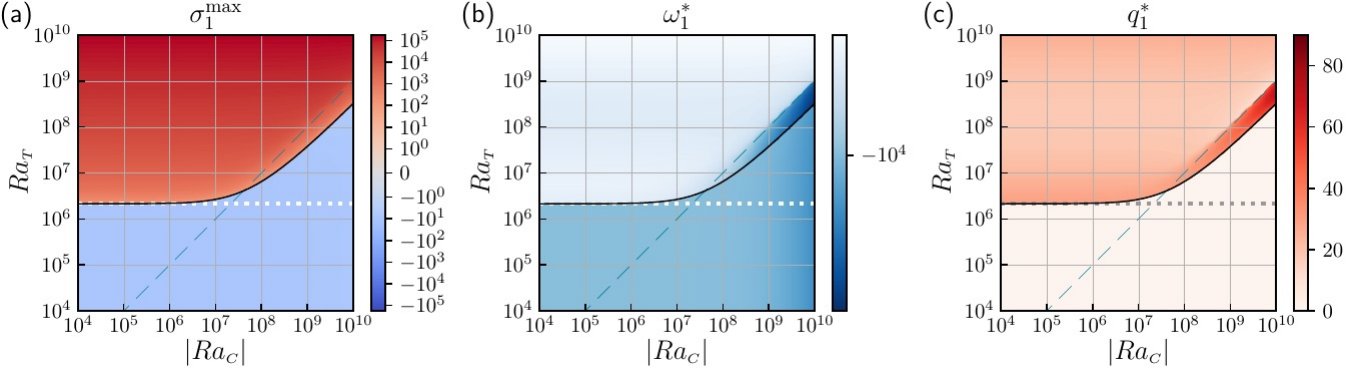}\\[0.1cm]
\includegraphics[width=\textwidth]{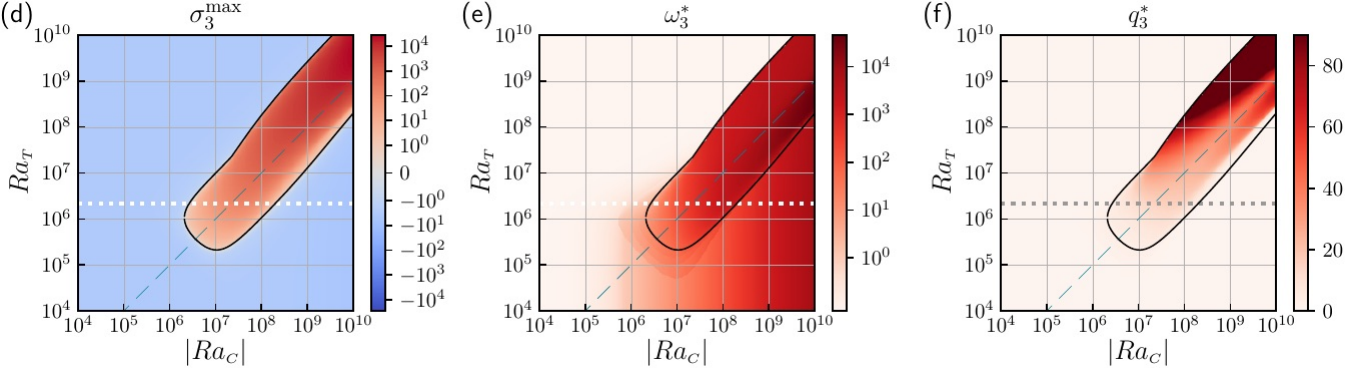}
\caption{Maximum growth rate $\sigmamax_\mu$, optimal frequency $\omega_\mu^*$ and optimal wavenumber $q_\mu^*$ defined in \Eq{sigmamax_mu} and \Eq{omega_mu} for (a)--(c) the modified thermal-Rossby mode of branch  $\mu=1$ and (d)--(f) the semi-convective mode of branch $\mu=3$. The solid curves are the neutral curves. The long dashed line represents $N_0^2=0$ and the dotted line is the critical Rayleigh number for pure thermal convection $\Raob$ given by \Eq{def:Raob}.}
\label{sigmamax13}
\end{figure}
This mode becomes unstable only when $\RaT > \Raob$, propagates in the prograde direction as $\omega_1^* < 0$ and has small spatial scales with large $q_1^*$. Thus, we interpret it as a modified version of the thermal-Rossby wave found in pure thermal convection. Curiously, this {\it modified thermal-Rossby mode} can become unstable for $N_0^2 > 0$. For a fixed $\RaT$, $\omega_1^*$ and $q_1^*$ are fairly insensitive to $\RaC$ when $N_0^2 < 0$, a behaviour we also observe in the spherical shell simulations (see Table 1). Near $N_0^2 = 0$, $|\omega_1^*|$ and $q_1^*$ increase rapidly but smoothly as $|\RaC|$ increases. As a result, $|\omega_1^*|$ and $q_1^*$ become significantly larger for $N_0^2 > 0$.

We now turn to $\sigmamax_3$, $\omega_3^*$ and $q_3^*$ shown in \Fig{sigmamax13}(d)--(f) respectively. It is obvious that this mode can become unstable even when $\RaT < \Raob$. The instability region takes the shape of a stripe such that the neutral curve is double-valued. With $\omega_3^* > 0$, it propagates in the retrograde direction, unlike the thermal Rossby waves. This is a genuine {\it semi-convective mode}. For $\RaT < \Raob$, this is mostly a large-scale mode with small $q_3^*$. \FF{sigmamax13}(d) shows that this mode can grow for both $N_0^2 < 0$ and $N_0^2 \geqslant 0$.

If we now compare \Fig{sigmamax13}(a) and (d) to \Fig{fig:max_sigma}(a), and then to \Fig{phase5}, we can see that in the spherical system, the emergence of the different flow patterns---thermal-like spirals, semi-convective spirals and large-scale semi-convective flows---at different parts of the $\RaC$--$\RaT$ plane is in qualitative agreement with the stability of the modified thermal-Rossby mode and the semi-convective mode. Interestingly, there is a region in \Fig{fig:max_sigma}(a) where both modes are linearly unstable. This corresponds to the region in \Fig{phase5} where small-scale prograde spirals and large-scale retrograde flows coexist and presumably only interact weakly due to the low Rayleigh numbers.

The analytically tractable Busse annulus (or the $\beta$-plane approximation) allows us to interpret the long-time nonlinear behaviour of the spherical system in terms of the stability of two linear modes. The success of this approach suggests that rotation and sloping boundary, captured by $\beta$ in \Eq{beta_def}, are the major physics contributing to the findings in \sect{sec:Ek5}. In the next section, we shall study the effects of rotation rate. The Busse annulus will again be valuable in understanding the results.

\section{Effects of the rotation rate}
\label{sec:largeEk}

\begin{figure}
\centering
\includegraphics[width=0.75\textwidth]{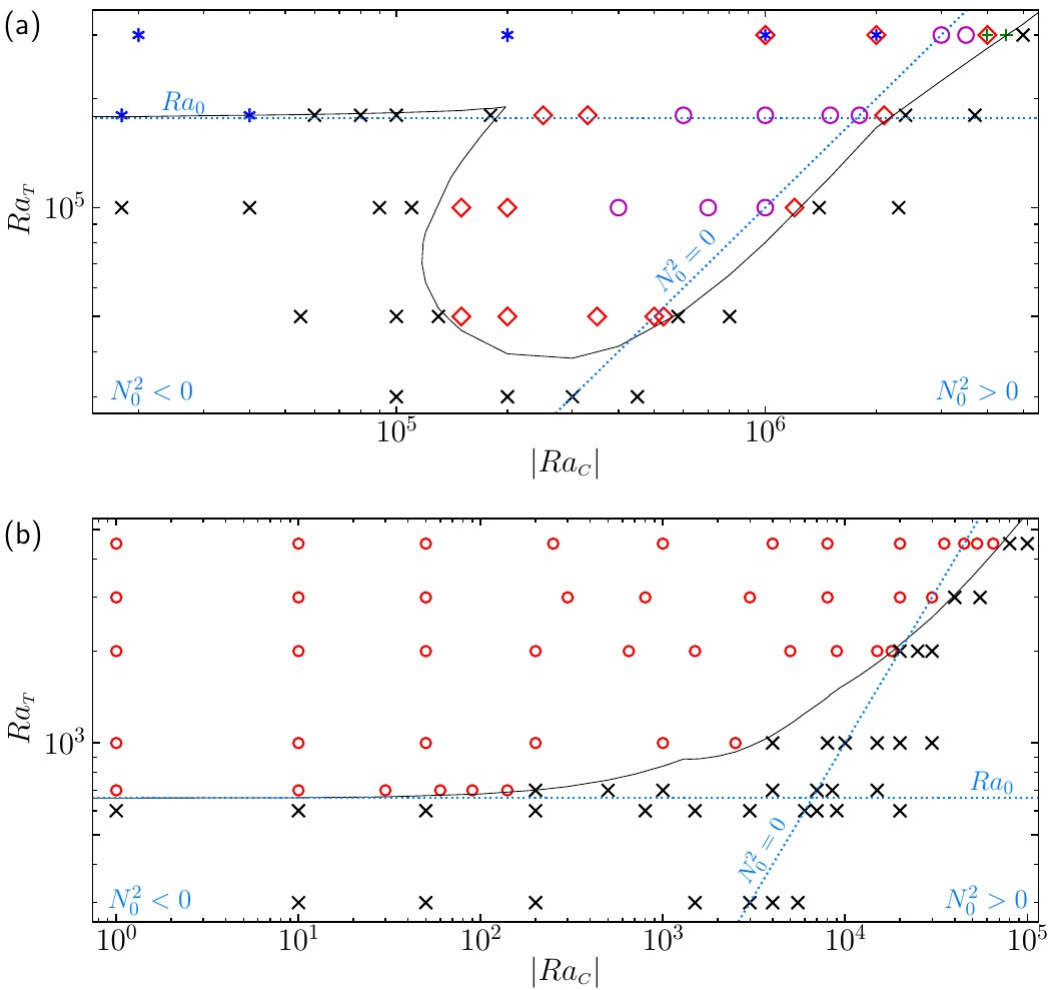}
\caption{(a) $\RaC$--$\RaT$ phase diagram for semi-convection in a spherical shell at $\Ek = 10^{-4}$ showing the flow morphology found at different Rayleigh numbers. The meanings of the symbols are same as in \Fig{phase5} and detailed in \sect{sec:morphology}. The solid black curve is the linear stability boundary discussed in \sect{sec:stab}. $N_0^2$ is the squared buoyancy frequency and $\Rao \approx 1.77 \times 10^5$ is the critical Rayleigh number of pure thermal convection. (b) Stability diagram for semi-convection in a spherical shell at $\Ek = 10^{-2}$. Red circles indicate the equilibrium state of rest is unstable and the system grows to a statistically steady state. Black crosses mean the system is globally stable. For this Ekman number, $\Rao \approx 6.61 \times 10^2$.}
\label{phase42}
\end{figure}

We now investigate the effects of $\Ek$ on semi-convection in a spherical shell. We perform simulations of \Eq{ndmodel} with $\Ek = 10^{-4}$ and $\Ek = 10^{-2}$, hence reducing the effects of rotation compared to \sect{sec:Ek5}. The results are summarised in the $\RaC$--$\RaT$ planes shown in \Fig{phase42}.
The meaning of the different symbols in \Fig{phase42}(a) for $\Ek = 10^{-4}$ is exactly the same as in \Fig{phase5}. For $\Ek = 10^{-2}$, we omit the classification of flow patterns and report only the stability of the system. The black solid curves are the linear stability boundaries, obtained in the same way described near the end of \sect{sec:stab}.

Comparing \Fig{phase42} and \Fig{phase5}, we notice that the region of instability recedes towards the large Rayleigh numbers as $\Ek$ decreases. This shows that for the parameter range studied here, the onset of semi-convection in a spherical shell is suppressed by rotation. A more striking feature here is that the semi-convective instability tongue disappears for $\Ek = 10^{-2}$ (or higher $\Ek$), see \Fig{phase42}(b). So in order for the system to become unstable at $\RaT < \Rao$, strong rotation is required. To shed light on this result, we turn to the $\beta$-plane model again and consider different values of $\beta$, recalling from \Eq{beta_def} that $\beta \sim \Ek^{-1}$.

\FF{neutral_3Ek} presents the neutral curves of the modified thermal-Rossby mode and the semi-convective mode for $\beta = 1.5 \times 10^2$, $1.5 \times 10^3$ and $1.5 \times 10^4$ (the two neutral curves for $\beta = 1.5 \times 10^5$ are shown in \Fig{fig:max_sigma}).
\begin{figure}
\centering
\includegraphics[width=\textwidth]{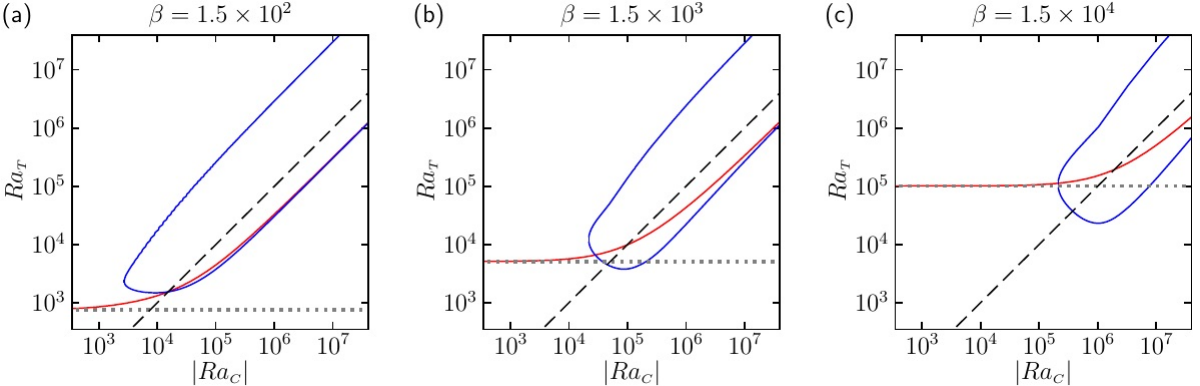}
\caption{Neutral curves of the modified thermal-Rossby mode (red) and the semi-convective mode (blue) for different values of $\beta$ in a Busse annulus. The long dashed line represents $N_0^2=0$ and the dotted line is the critical Rayleigh number for pure thermal convection $\Raob$ given by \Eq{def:Raob}.}
\label{neutral_3Ek}
\end{figure}
Similar to the spherical system, the neutral curves shift towards large Rayleigh numbers when the rotation increases and the instability tongue below $\RaT = \Raob$ disappears at weak rotation (e.g. $\beta = 1.5 \times 10^2$). Examining the neutral curve for each mode separately reveals that while rotation inhibits the onset of both modes, the suppression is more severe for the modified thermal-Rossby mode. It is clear from \Fig{neutral_3Ek} that $\Raob$ (dotted line) is a tight lower bound to the neutral curve of the modified thermal-Rossby mode. In the limit of large $\beta$, \cite{Busse86a} finds that
\begin{equation}
\Raob \approx \beta^{\frac43} \cdot \frac3{2^\frac23} \bigg( \frac{Pr}{1+Pr} \bigg)^\frac43.
\label{Raob_big}
\end{equation}
For the semi-convective mode, let $\RaTtip$ be the value of $\RaT$ at the lowest tip of its neutral curve. Our asymptotic analysis (full details to be presented elsewhere) in the limit of $\tau \to 0$ and for large $\beta$ gives,
\begin{equation}
\RaTtip \sim \beta \cdot \left( \frac{\tau Pr}{1+Pr} \right)^{\frac12}.
\label{RaTtip}
\end{equation}
Thus, $\RaTtip < \Raob$ for sufficiently large $\beta$. Then, as $\beta$ decreases, $\RaTtip$ decreases slower than $\Raob$ does, hence it is possible $\RaTtip$ could become larger than $\Raob$ for $\beta$ below some value. This is demonstrated by the sequence shown in \Fig{neutral_3Ek}. Interestingly, in their linear stability study, \cite{Monville19} found a scaling similar to \Eq{RaTtip} for the onset of fingering convection at low $\Ek$ in a full sphere.

Concerning the different flow morphology at $\Ek = 10^{-4}$ in \Fig{phase42}(a), it mostly follows a similar pattern as for $\Ek=10^{-5}$ in \Fig{phase5}, with an apparent difference: for the series of simulations just above $\Rao$ at $\RaT = 1.8 \times 10^5$, there is a gap of stability ($\times$) between the thermal-like spirals (\BlueAst) and the narrow-band large-scale semi-convective flows (\RedDia)---a point we allude to below \Eq{stab_bnd}. We can again understand this using results of the Busse annulus. Referring to \Fig{neutral_3Ek}, the neutral curve of the modified thermal-Rossby mode bends above $\Raob$ for $|\RaC| > 0$. However, for strong rotation, significant deviation from $\Raob$ occurs only at large values of $|\RaC|$ that fall inside the instability region of the semi-convective mode (e.g. \Fig{neutral_3Ek}(c)). On the other hand, for moderate rotation rates, noticeable deviation may appear outside the semi-convective instability region (e.g. \Fig{neutral_3Ek}(b)). This is the case for the spherical system at $\Ek = 10^{-4}$.

\section{Discussion and conclusion}

We have investigated the long-time nonlinear behaviour of semi-convection in a rotating spherical shell of radius ratio $\Gamma=0.6$. We focus on low Rayleigh numbers near the onset of convection. The flow is driven by fixed temperature and composition gradients imposed at the boundaries with no internal source. The stress-free boundary condition is employed for the velocity. We fix $\Pr=0.3$ and $\Le=10$, and explore the global (nonlinear) stability and convection patterns on the $\RaC$--$\RaT$ phase plane at three different $\Ek$. Both $N_0^2<0$ and $N_0^2>0$ are considered.

We have also considered semi-convection in a Busse annulus or, equivalently, on a $\beta$-plane. The main advantage of this analytically tractable model is that it allows a clear interpretation of the linear stability of the system in terms of two distinct modes: the modified thermal-Rossby mode and the semi-convective mode. Remarkably, we find this interpretation can be carried over to understand many of the observations made in the numerical simulations of the spherical system.

The phase diagram for $\Ek=10^{-5}$ (\Fig{phase5}) shows many signatures of double-diffusive systems such as instabilities at $N_0^2 > 0$ and for $\RaT < \Rao$, where $\Rao$ is the critical Rayleigh number for pure thermal convection. We find a wide range of semi-convective flow patterns including spirals that propagate in the retrograde direction, in contrast to the thermal-Rossby waves in pure thermal convection. Analogous to the results in \Fig{fig:max_sigma} for the Busse annulus, the region of instability in \Fig{phase5} can roughly be viewed as a union of two sectors that are respectively occupied by modified thermal convective flows (\BlueAst,\OrgTri) and by semi-convective flows (\RedDia,\thinDia,\PurCir,\GrnCross). Both classes of flow can be found on either side of the neutral stability boundary $N_0^2 = 0$. In particular, semi-convective flows can be preferred to the thermal-like spirals for $N_0^2 < 0$ (and $\RaT > \Rao$). This is similar to fingering convection, where experimental \citep{Hage10,Kellner14} and numerical \citep{Yang15} studies in non-rotating systems show that fingers can be preferred to Rayleigh-B\'enard rolls well below neutral stability (even though linear stability analysis by \cite{Schmitt11} shows that they grow at a slower rate). At the same time, \Fig{phase5} shows that thermal-like spirals can exist for $N_0^2 > 0$ (together with a semi-convective flow). These results are consistent with the linear analysis of the Busse annulus where the neutral curves in \Fig{fig:max_sigma} indicate that the semi-convective mode can become unstable for $N_0^2 < 0$ and the modified thermal-Rossby mode can grow for $N_0^2 > 0$ (albeit at a slower rate than the semi-convective mode). However, we note that there are features in \Fig{phase5} that are not captured by the simple linear results in \sect{sec:bplane}. For example, the coexistence of retrograde spirals and retrograde large-scale flows (\DiaCross, \CirCross), or the more complex shape of the stability boundary at $\RaChibnd$. A more detailed analysis of the Busse annulus and the spherical system \Eq{ndmodel} is needed to understand these. 

We have also examined the effects of $\Ek$ and find that the semi-convective instability tongue disappears at large $\Ek$. The instability tongue represents the destabilisation of an otherwise stable system at $\RaT < \Rao$ by the addition of a suitable amount of bottom-heavy composition gradient. Similar phenomena have been reported in early linear analysis of rotating double-diffusive systems in the Cartesian geometry by \cite{Masuda78} and \cite{Pearlstein81}. An instability tongue below the onset of pure compositional convection, which becomes more prominent at small $\Ek$, has also been reported in rotating fingering convection in spherical geometry \citep{Monville19}. Here we attribute the loss of such destabilisation at weak rotation to the fact that, comparing to the modified thermal-Rossby mode, the semi-convective mode is more resilient to the suppression by rotation. We emphasise that because of the rapid rotation assumption built into the approximation, the Busse annulus, as well as the expressions \Eq{Raob_big} and \Eq{RaTtip}, are only relevant to the spherical shell geometry for small $\Ek$. We have not explored the limit of validity of the $\beta$-plane approximation as $\Ek$ increases.

Finally, rotating double-diffusive convection bears a strong resemblance to rotating magnetoconvection with an imposed azimuthal magnetic field in the Busse annulus \citep{Hori14}. In this simplified system, the analogy between composition perturbation and axial electric current implies that semi-convection at large $\Le$ is analogous to magnetoconvection at large Roberts number, the ratio of thermal diffusivity to magnetic  diffusivity (i.e. the slowly diffusing component is the magnetic field). The analogy is not exact however, since the magnetic induction is produced through the distortion of the imposed magnetic field by the azimuthal gradient of the velocity while the imposed background composition is directly advected by the radial velocity. Nevertheless, the two systems exhibit closely related behaviour: the slow semi-convective mode shares key properties with the slow Magneto-Coriolis Rossby wave, propagating in the retrograde direction at a lower frequency than the thermal Rossby waves and preferentially selecting lower azimuthal wavenumbers. In magnetoconvection, the emergence of this slow retrograde mode is also accompanied by a reduction in the critical thermal Rayleigh number. Future work will explore in more detail the analogy between the two systems.

\section*{Acknowledgements}
\sloppy{
This work was supported by the UK Science and Technology Facilities Council [ST/W001039/1; UKRI1201]. This work used the DiRAC Data Intensive service (CSD3) at the University of Cambridge, managed by the University of Cambridge University Information Services on behalf of the STFC DiRAC HPC Facility (www.dirac.ac.uk). The DiRAC component of CSD3 at Cambridge was funded by BEIS, UKRI and STFC capital funding and STFC operations grants. DiRAC is part of the UKRI Digital Research Infrastructure. The authors acknowledge the Rocket and Comet HPC facility at Newcastle University for providing computational resources that have contributed to the research results reported within this paper.\\
}

\noindent
{\bf Declaration of interests.} The authors report no conflict of interest.\\

\noindent
For the purpose of open access, the authors have applied a Creative Commons Attribution (CC BY) licence to any Author Accepted Manuscript version arising from this submission.


\bibliographystyle{jfm}

\bibliography{oddc_low}

\end{document}